\documentclass[reprint,amsmath,amssymb,aps,prl,tightenlines,nobibnotes,superscriptaddress,nolongbibliography]{revtex4-2}

\usepackage{graphicx}
\usepackage{amsmath}
\usepackage{amssymb}
\usepackage{pifont}
\usepackage[T1]{fontenc}
\usepackage[utf8]{inputenc}

\begin{document}
\raggedbottom

\title{Mechanics of vesicle budding with finite interface width: Abrupt neck closure at a fold}
\author{Wenhui Xie}
\affiliation{Department of Physics, College of Physical Science and Technology, Xiamen University, Xiamen 361005, People's Republic of China}
\author{Rui Ma}
\email{ruima@xmu.edu.cn}
\affiliation{Department of Physics, College of Physical Science and Technology, Xiamen University, Xiamen 361005, People's Republic of China}
\affiliation{Fujian Provincial Key Laboratory for Soft Functional Materials Research, Research Institute for Biomimetics and Soft Matter, Xiamen University, Xiamen 361005, People's Republic of China}

\begin{abstract}
Phase separation on a membrane can drive budding through the line tension of the domain boundary. In most theories this boundary is a line of zero width, and its line tension can constrict the neck between the domain and the rest of the vesicle continuously down to zero radius. Real domain boundaries, however, are diffuse interfaces of finite width, and how such an interface closes a neck remains open. We address this question by coupling Helfrich bending to a Flory--Huggins free energy with a square-gradient term at zero spontaneous curvature. As phase separation strengthens, the neck radius decreases faster than the interface width, so the interface eventually becomes wider than the neck. For narrow interfaces the neck still closes nearly continuously, whereas for wider interfaces a stable open-neck bud persists up to a fold bifurcation, where the energy barrier protecting it vanishes and the neck closes abruptly. For still wider interfaces the vesicle buds directly from a pear shape. Using a reduced model, we trace this fold to the force with which the interface constricts the neck. For a sharp interface this force is independent of the neck radius, whereas for a finite-width interface it is non-monotonic, with a minimum where the neck radius and the interface width are comparable.
\end{abstract}

\maketitle


Membrane budding, in which a patch of membrane bulges out and pinches off as a vesicle, is central to endocytosis, intracellular trafficking, and the release of enveloped viruses~\cite{McMahonGallop2005Membrane,Hurley2010Membrane}. Liquid--liquid phase separation on membranes~\cite{VeatchSL2005Miscibility,dragwidge2024biomolecular,murai2024transmembrane} can itself drive budding through the line tension of a domain boundary~\cite{BaumgartT2003Imaging,StanichCynthiaA2013Coarsening}.

Theories of domain-induced budding treat the boundary as a line of zero width whose line tension acts by shortening it~\cite{LIPOWSKYR1992BUDDING,JULICHERF1993DOMAIN-INDUCED,LipowskyR2003Domains,AllainJ-M2006Budding}, often with a phase-dependent spontaneous curvature~\cite{KuzminPI2005Line,ParthasarathyRaghuveer2006Curvature}. At zero pressure difference and equal Gaussian rigidities, the boundary then sits at the neck, which constricts continuously as the line tension grows until it closes~\cite{JulicherLipowsky1996Shape}. A real boundary is a diffuse interface of finite width, and its line tension emerges from the composition profile across it~\cite{Honerkamp-Smith2009Anintroduction,Wolff2026}. A closing neck must eventually become narrower than such a boundary, where the sharp-interface picture no longer applies. Diffuse-interface vesicle models~\cite{TaniguchiT1996Shape,JiangY2000Phase,WangX2008Modelling,LowengrubJS2009Phase} contain this width, but either keep the deformations weak~\cite{TaniguchiT1996Shape,JiangY2000Phase} or fix the width as a numerical parameter whose effect on neck closure is not examined~\cite{WangX2008Modelling,LowengrubJS2009Phase}. How a boundary of finite width closes a neck has therefore not been resolved.

Here, we address this question by coupling Helfrich bending~\cite{HelfrichW1973Elastic} to a Flory--Huggins free energy with a Cahn--Hilliard square-gradient term~\cite{CahnJohnW1958Free}, at zero spontaneous curvature, so that budding is driven by the line tension alone and the interface width follows from local thermodynamics.

We show that, unlike a sharp interface, an interface of finite width can close the neck abruptly at a fold bifurcation of the open-neck state. Using a reduced model, we trace this fold to the non-monotonic force with which the interface constricts the neck.

\begin{figure*}[t]
    \centering
        \centering
    \includegraphics[width=\linewidth]{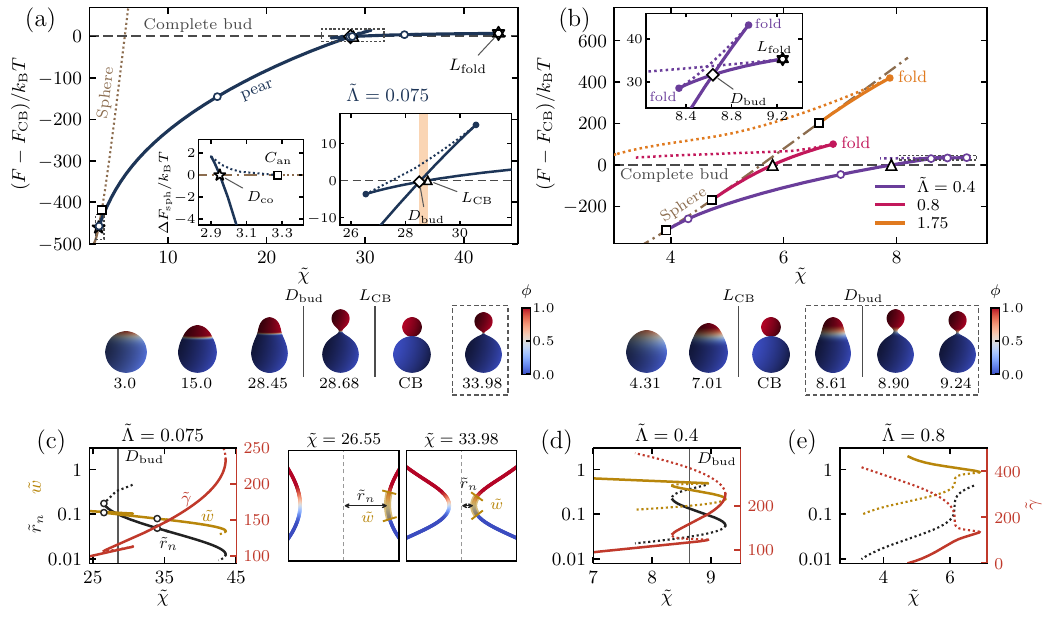}
    \caption{\textbf{Equilibrium branches and routes to complete budding.} (a) Energy $F-F_{\rm CB}$ versus $\tilde{\chi}$ for $\tilde{\Lambda}=0.075$, measured from the complete-budding limit shape (CB, dashed line), in which two spheres are joined at a closed neck. The blue curve is the deformed branch induced by phase separation, and the brown dash-dotted curve is the uniform sphere, dotted beyond $C_{\rm an}$. Symbols mark $D_{\rm co}$ (\ding{73}), $C_{\rm an}$ ($\square$), $D_{\rm bud}$ ({\large$\diamond$}), $L_{\rm CB}$ ($\triangle$), and $L_{\rm fold}$ (\ding{65}). The left inset enlarges the dotted box near the onset of phase separation, with energies measured from the sphere; the right inset enlarges the dotted box near the Gibbs loop, and the shading marks the interval in which the open-neck shape is lowest in energy. (b) Branches for $\tilde{\Lambda}=0.4$ (purple), $0.8$ (pink), and $1.75$ (orange); all share the sphere curve, which is unstable beyond the $C_{\rm an}$ of each $\tilde\Lambda$; the inset enlarges the Gibbs loop at $\tilde\Lambda=0.4$. The shapes below (a) and (b) are taken at the open circles and at CB, colored by $\phi$; shapes in dashed boxes are metastable and higher in energy than CB. (c)--(e) Neck radius $\tilde r_n$ and interface width $\tilde w$ (left axes, logarithmic) and line tension $\tilde\gamma$ (right axes) for $\tilde{\Lambda}=0.075$, $0.4$, and $0.8$, respectively; vertical lines mark $D_{\rm bud}$. The neck sections to the right of (c) are taken at its open circles, with $\tilde r_n$ measured from the axis (dashed) and $\tilde w$ along the contour. Solid (dotted) curves indicate stable (unstable) solutions, and filled dots indicate folds. All results are for $\phi_0=0.2$ and $\epsilon=0.2$.}
    \label{fig:morphological-transitions}
\end{figure*}

We consider a closed, axisymmetric fluid membrane $\Omega$ with bending rigidity $\kappa$ and mean curvature $H$. The proteins are coarse-grained into phase-separating units of area $a_p$ (complexes or small clusters), and $\phi$ is their local area fraction. Following earlier models that couple membrane bending to composition~\cite{AndelmanKawakatsuKawasaki1992Equilibrium,Seifert1993Curvature}, the free energy $F=F_b+F_{\mathrm{int}}+F_p$ consists of the Helfrich bending energy~\cite{HelfrichW1973Elastic}, a Flory--Huggins interaction~\cite{Flory1942Thermodynamics,Huggins1941Solutions} with a Cahn--Hilliard gradient term~\cite{CahnJohnW1958Free}, and the mixing entropy:
\begin{equation}
    F_b = \int_{\Omega} \frac{\kappa}{2}(2H-C_0 \phi)^2 dA,
\end{equation}
\begin{equation}
    F_{\mathrm{int}} = \int_{\Omega} \left[\frac{\chi}{a_p}\phi(1-\phi) + \frac{\Lambda}{a_p} |\nabla \phi|^2 \right]dA,
\end{equation}
\begin{equation}
    F_{p} = \int_{\Omega} \left\{ \frac{k_{\mathrm B}T}{a_p}\left[ \phi \ln\phi + (1-\phi)\ln(1-\phi)\right]\right\}dA.
\end{equation}
Here $\chi$ is the interaction energy, whose increase promotes phase separation; $\Lambda$ is the gradient coefficient; $\nabla$ is the surface gradient; and $C_0$ couples curvature to composition~\cite{LeiblerAndelman1987Ordered}. We set $C_0=0$, so that shape transformations arise from phase separation alone. The Gaussian-curvature energy is omitted because it is constant for the fixed-topology shapes compared here, and a composition-dependent Gaussian rigidity is not included~\cite{BaumgartT2005Membrane,DasSL2009Neck}. All results are stationary states of $F$ at fixed total membrane area $A$ and fixed protein number $N=a_p^{-1}\int_\Omega\phi\,dA$. The enclosed volume adjusts freely, i.e., there is no pressure difference across the membrane~\cite{JulicherLipowsky1996Shape}. Across the interface between the two phases, with $s$ the arclength, the composition profile sets the interface width $w=(\phi_{\max}-\phi_{\min})/\max_s|\partial_s\phi|$ and the emergent line tension $\gamma=(2\Lambda/a_p)\int(\partial_s\phi)^2\,\mathrm{d}s$~\cite{SM}. The shape equations~\cite{OuYangHelfrich1987Instability} and boundary conditions are given in the Supplemental Material~\cite{SM}.

We rescale the lengths by $R_0$, defined through the total membrane area $A=4\pi R_0^2$. Stationary states then depend on four dimensionless parameters~\cite{SM}: the mean protein area fraction $\phi_0=a_pN/A$; the interaction strength $\tilde\chi=\chi/k_{\mathrm B}T$; the gradient coefficient $\tilde\Lambda=\Lambda/(R_0^2k_{\mathrm B}T)$, which together with $\tilde\chi$ sets the interface width, $w/R_0\propto\tilde\Lambda^{1/2}$ at fixed $\tilde\chi$; and $\epsilon=\kappa a_p/(k_{\mathrm B}TR_0^2)$, the ratio of the bending rigidity to the mixing free energy of an area $R_0^2$. We take $\phi_0=0.2$ and $\epsilon=0.2$ ($\kappa=20k_{\mathrm B}T$, $R_0=100\,\mathrm{nm}$, $a_p=100\,\mathrm{nm}^2$) and vary $\tilde\chi$ and $\tilde\Lambda$. Energies are reported as $\tilde{F}=F/k_{\mathrm B}T$ and line tensions as $\tilde\gamma=\gamma R_0/k_{\mathrm B}T$. The range $\tilde{\Lambda}=0.075$--$0.8$ corresponds to computed interface widths of $11$--$88\,\mathrm{nm}$ and line tensions of $4.5$--$5.6\,\mathrm{pN}$ where budding sets in~\cite{SM}. Line tensions of this order are measured for fluid lipid domains~\cite{TianA2007Line}.

\begin{figure*}[t]
    \centering
    \includegraphics[width=\linewidth]{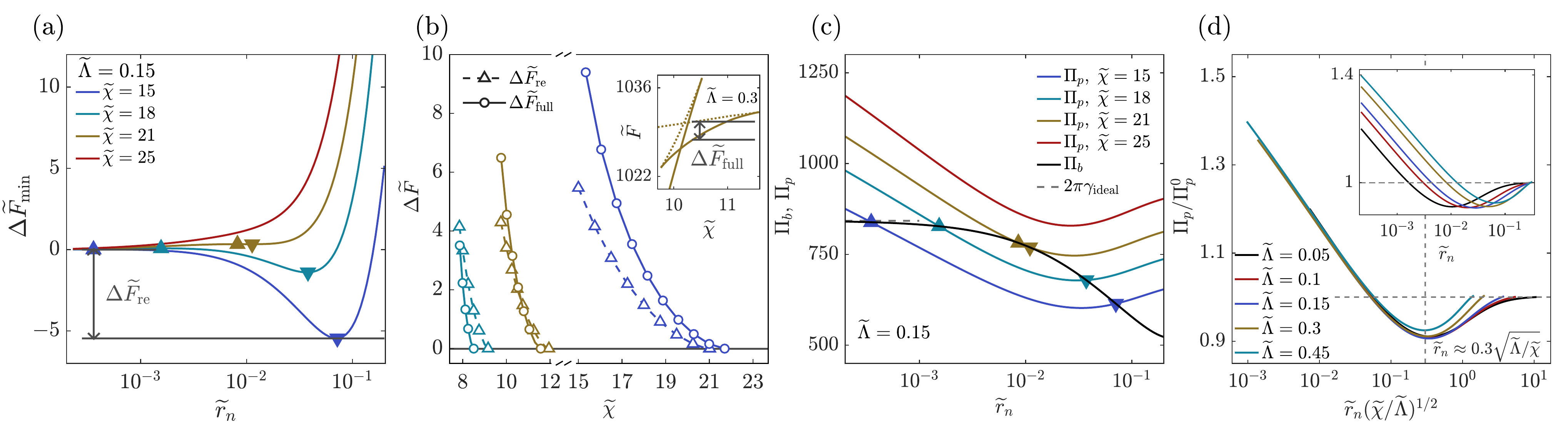}

     \caption{\textbf{Barrier against neck closure and its disappearance at the fold.}
   (a) Constrained landscape $\Delta\tilde{F}_{\mathrm{min}}(\tilde{r}_n)$ of the reduced model, measured from its value as $\tilde{r}_n\to0$. Triangles mark the stable open-neck minima ($\blacktriangledown$) and the neighboring unstable maxima ($\blacktriangle$). (b) Barrier height $\Delta\tilde{F}$ versus $\tilde{\chi}$ for $\tilde\Lambda=0.15$, $0.3$, and $0.45$ (blue, ochre, and cyan, respectively). Dashed curves with triangles show the barrier $\Delta\tilde{F}_{\rm re}$ of the reduced model, defined in (a), and solid curves with circles show the barrier $\Delta\tilde{F}_{\rm full}$ of the full stationary branches. The inset shows $\tilde F(\tilde\chi)$ near the Gibbs loop and defines $\Delta\tilde{F}_{\rm full}$. (c) Bending resistance $\Pi_b$ (black) and interfacial pull $\Pi_p$, in units of $k_{\mathrm B}T/R_0$. The gray dashed line marks $2\pi\gamma_{\rm ideal}$, the value at which $\Pi_b$ saturates as $\tilde r_n\to0$. Triangles mark $\Pi_p=\Pi_b$, i.e., the extrema in (a). (d) Normalized pull $\Pi_p/\Pi_p^0$, with $\Pi_p^0$ its value at $\tilde{r}_n=0.3$, versus $\tilde{r}_n(\tilde{\chi}/\tilde{\Lambda})^{1/2}$ at the fold of the reduced model, $\tilde\chi=\tilde\chi_c$. Gray dashed lines mark the normalization $\Pi_p/\Pi_p^0=1$ and the minimum. The inset shows the same data versus the unscaled neck radius $\tilde{r}_n$. All results are for $\phi_0=0.2$ and $\epsilon=0.2$.}
    \label{fig:energy-barrier}
\end{figure*}

The stationary shapes are of three types [Fig.~\ref{fig:morphological-transitions}(a),(b)]: the uniform sphere; a phase-separated pear shape without a neck; and an open-neck bud with neck radius $r_n$. As $r_n\to0$ the open-neck shapes approach complete budding, a limit shape of two spheres joined at a closed neck~\cite{SM}. For each $\tilde\Lambda$ we follow the stationary solutions and their stability by numerical continuation in $\tilde\chi$~\cite{SM}.

We first consider $\tilde{\Lambda}=0.075$ and compare, as functions of $\tilde{\chi}$, the energies of the sphere and of the branch of deformed shapes, both measured from complete budding [Fig.~\ref{fig:morphological-transitions}(a)]. Neither the sphere nor the complete-budding energy depends on $\tilde\Lambda$~\cite{SM}. With increasing $\tilde\chi$ the lowest-energy state changes three times. At $D_{\rm co}$ ($\tilde\chi\approx2.95$) it switches discontinuously from the sphere to the deformed branch, slightly below the linear-instability threshold of the sphere, $C_{\rm an}$ ($\tilde\chi\approx3.28$) [left inset of Fig.~\ref{fig:morphological-transitions}(a)]~\cite{SM}. The deformed branch begins with pear shapes. Near budding the branch folds back twice, forming a Gibbs loop in $F(\tilde\chi)$ [right inset of Fig.~\ref{fig:morphological-transitions}(a)]. The lowest-energy state then switches from the pear to the open-neck shape at $D_{\rm bud}$ ($\tilde\chi\approx28.5$), where their stable parts cross, and to complete budding at $L_{\rm CB}$ ($\tilde\chi\approx28.8$). Beyond $L_{\rm CB}$ the open-neck part persists as a metastable state up to a fold bifurcation, $L_{\rm fold}$ ($\tilde\chi\approx43.5$), where $\tilde r_n\approx0.013$.

Along the stable open-neck part the line tension $\tilde\gamma$ grows monotonically with increasing $\tilde\chi$, as in the classical line-tension-driven pathway, while $\tilde r_n$ and $\tilde w$ both decrease, $\tilde w$ more slowly [Fig.~\ref{fig:morphological-transitions}(c)]. Where this part begins the neck radius exceeds the interface width ($\tilde r_n\approx0.17$, $\tilde w\approx0.11$) [left neck section in Fig.~\ref{fig:morphological-transitions}(c)]; the two are equal close to $D_{\rm bud}$ ($\tilde r_n\approx\tilde w\approx0.10$); and at larger $\tilde\chi$ the neck radius is the smaller [right neck section in Fig.~\ref{fig:morphological-transitions}(c)].

At larger $\tilde\Lambda$ ($\tilde\Lambda=0.4$ and $0.8$), the interface is wider and its width exceeds the neck radius on every open-neck solution [Fig.~\ref{fig:morphological-transitions}(d),(e)]. At $\tilde\Lambda=0.4$ the Gibbs loop and $L_{\rm fold}$ persist, but $D_{\rm bud}$ now lies above $L_{\rm CB}$ [Fig.~\ref{fig:morphological-transitions}(b) and its inset]. The open-neck bud is therefore never lowest in energy, but metastable, separated from complete budding by an energy barrier. At $\tilde\Lambda=0.8$ the Gibbs loop has disappeared and all open-neck solutions are unstable, so the deformed vesicle is either pear-shaped or completely budded [Fig.~\ref{fig:morphological-transitions}(b),(e)]. At $\tilde\Lambda=1.75$ the stable deformed shapes lie entirely above complete budding, so the sphere, while still stable, switches directly to complete budding at $\tilde\chi\approx5.6$ [Fig.~\ref{fig:morphological-transitions}(b)].

At $\tilde\Lambda=0.075$ and $0.4$ the stable open-neck part lies between two folds, the lower fold of the Gibbs loop and $L_{\rm fold}$ [Fig.~\ref{fig:morphological-transitions}(c),(d)]. With increasing $\tilde\Lambda$ these two folds approach and annihilate between $\tilde{\Lambda}=0.56$ and $0.8$~\cite{SM}. At $\tilde{\Lambda}=0.8$ only the fold that ends the pear branch remains, and a near-vertical kink at $\tilde\chi\approx6.15$ marks where the pair merged [Fig.~\ref{fig:morphological-transitions}(e)].

We now use a reduced model, which extends a previously introduced four-region geometry~\cite{JulicherLipowsky1996Shape} to a diffuse interface~\cite{SM}, to explain why the stable open-neck part ends at a fold. The shape is prescribed as two spherical caps, protein-poor and protein-rich, joined through a neck of radius $\tilde{r}_n$ whose curvature is taken from the full solutions. The composition is a prescribed $\tanh$ profile of width $\tilde\xi=\xi/R_0$ across the neck. Area and protein number fix the cap radii, so the free energy depends on only two variables, $\tilde{r}_n$ and $\tilde\xi$. Minimizing the free energy over $\tilde\xi$ at each $\tilde{r}_n$ yields the constrained landscape $\tilde{F}_{\mathrm{min}}(\tilde{r}_n)$, with $\tilde{r}_n$ the reaction coordinate toward complete budding.

At $\tilde{\Lambda}=0.15$ and $\tilde{\chi}=15$ this landscape has a local minimum, the stable open-neck state ($\blacktriangledown$), and a local maximum at a much smaller radius ($\blacktriangle$), the barrier against neck closure [Fig.~\ref{fig:energy-barrier}(a)]. Increasing $\tilde{\chi}$ brings the two extrema together ($\tilde\chi=18$) until, at $\tilde{\chi}_c\approx21$, they merge into a stationary inflection point, $\partial\tilde{F}_{\mathrm{min}}/\partial\tilde{r}_n=\partial^2\tilde{F}_{\mathrm{min}}/\partial\tilde{r}_n^2=0$, the fold of the stationary branch. For $\tilde{\chi}>\tilde{\chi}_c$ ($\tilde\chi=25$) the landscape has no minimum and the neck closes.

The barrier heights of the reduced model, $\Delta\tilde{F}_{\rm re}$ [Fig.~\ref{fig:energy-barrier}(a)], and of the full model, $\Delta\tilde{F}_{\rm full}$ [inset of Fig.~\ref{fig:energy-barrier}(b)], both decrease monotonically with $\tilde{\chi}$ and vanish at the fold, and the two agree to within a factor of two [Fig.~\ref{fig:energy-barrier}(b)]. The barriers are a fraction of the bending rigidity, below $10\,k_{\mathrm B}T$ for $\kappa=20k_{\mathrm B}T$, so the open-neck state is only weakly metastable, with estimated lifetimes from microseconds to about a minute~\cite{SM}.

\begin{figure}
    \centering
    \includegraphics[width=1\linewidth]{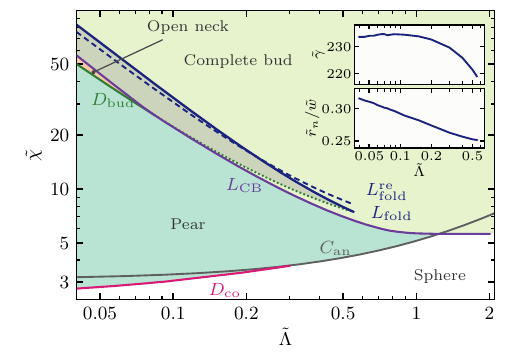}
    \caption{\textbf{Phase diagram of protein-induced vesicle budding.} Background colors indicate the lowest-energy morphology among the computed axisymmetric states in the $(\tilde\Lambda,\tilde\chi)$ plane. Curves interpolate the computed transition points of sphere--pear coexistence $D_{\rm co}$ (pink), the first-order pear-to-budding transition $D_{\rm bud}$ (green), and the boundary $L_{\rm CB}$ (purple), above which complete budding is lowest in energy. $D_{\rm bud}$ is dotted where it lies above $L_{\rm CB}$ ($\tilde\Lambda\gtrsim0.083$). The fold of the open-neck branch, $L_{\rm fold}$ (blue solid), ends at $\tilde\Lambda\approx0.56$, where it meets $D_{\rm bud}$~\cite{SM}; the blue dashed line is the fold $L_{\rm fold}^{\rm re}$ of the reduced model. The gray line is the analytical linear-instability boundary $C_{\rm an}$, $\tilde{\chi}_{\rm an}=2\tilde{\Lambda}+[2\phi_0(1-\phi_0)]^{-1}$. In the gray band below $L_{\rm fold}$, the open-neck state is lowest in energy when complete budding is excluded. The insets show the line tension $\tilde\gamma$ computed on the vesicle (top) and the ratio of neck radius to interface width (bottom) along $L_{\rm fold}$. All results are for $\phi_0=0.2$ and $\epsilon=0.2$.}
    \label{fig:phase-diagram}
\end{figure}

To identify the origin of the fold, we split the slope of $F_{\mathrm{min}}$ along the optimal width $\tilde\xi^*(\tilde{r}_n)$~\cite{SM} as
\begin{equation}
    \frac{dF_{\mathrm{min}}}{dr_n}=\Pi_p-\Pi_b,
\end{equation}
where $\Pi_b\equiv-dF_b/dr_n$ is the bending resistance to neck constriction and $\Pi_p\equiv d(F_p+F_{\mathrm{int}})/dr_n$ the pull of the interface; stationary states satisfy $\Pi_p=\Pi_b$. The two forces at $\tilde\Lambda=0.15$ are compared in Fig.~\ref{fig:energy-barrier}(c). The resistance follows from the prescribed neck curvature and is essentially geometric. It is the same curve for every $\tilde\chi$, varies by less than $1\%$ with $\tilde\Lambda$, and rises monotonically as the neck radius decreases. The pull is non-monotonic. As the neck radius decreases, it falls to a minimum, which we call the weak point, and then rises again [Fig.~\ref{fig:energy-barrier}(c)]. At $\tilde\chi=15$ it crosses the resistance twice. Between the crossings the resistance exceeds the pull, so the wide-neck crossing ($\blacktriangledown$) is stable, whereas the narrow-neck one ($\blacktriangle$) is unstable and marks the top of the energy barrier. Raising $\tilde\chi$ lifts the whole pull curve, so the crossings approach and merge near $\tilde\chi=21$, the fold, and at $\tilde\chi=25$ the pull exceeds the resistance everywhere, so the neck closes. The fold is thus produced by the non-monotonic pull, which arises only for an interface of finite width.

The weak point lies where the neck radius $\tilde r_n$ is comparable to the interface width $\tilde w=2\tilde\xi^*$. For $\tilde{\Lambda}$ from $0.05$ to $0.45$, each with $\tilde\chi=\tilde\chi_c(\tilde\Lambda)$ at its fold, the pull normalized by its value at $\tilde r_n=0.3$, $\Pi_p/\Pi_p^0$, falls nearly on one curve versus $\tilde{r}_n(\tilde{\chi}/\tilde{\Lambda})^{1/2}$, with a minimum at $\tilde{r}_n\approx0.3(\tilde{\Lambda}/\tilde{\chi})^{1/2}$ [Fig.~\ref{fig:energy-barrier}(d)]~\cite{SM}. As $\tilde{\Lambda}\to0$ the weak point keeps its depth but moves to vanishing neck radius [inset of Fig.~\ref{fig:energy-barrier}(d)]~\cite{SM}. The pull is then nearly constant at all larger neck radii, as for a prescribed line tension, and the fold, confined to the last stage of closure, degenerates into the continuous neck closure of the narrow-interface limit. In that limit the neck closes once $2\pi\gamma$ exceeds $\Pi_b(\tilde r_n\to0)=2\pi\gamma_{\rm ideal}$ [Fig.~\ref{fig:energy-barrier}(c)], which is the classical ideal-neck condition $\gamma>\gamma_{\rm ideal}=2\kappa(1/R_1+1/R_2)$~\cite{JulicherLipowsky1996Shape,YangP2017General,SM}, with $R_1=\sqrt{1-\phi_0}R_0$ and $R_2=\sqrt{\phi_0}R_0$ the radii of the two spheres at complete budding.

These results are summarized in the phase diagram of Fig.~\ref{fig:phase-diagram}. For small $\tilde{\Lambda}$ there are two narrow regions: between $D_{\rm co}$ and $C_{\rm an}$ the pear shape is lowest in energy while the sphere is still stable~\cite{SM}, and between $D_{\rm bud}$ and $L_{\rm CB}$ the open-neck bud (orange) is lowest in energy. Both close as $\tilde{\Lambda}$ increases, where $D_{\rm bud}$ meets $L_{\rm CB}$ ($\tilde\Lambda\approx0.083$) and where $D_{\rm co}$ meets $C_{\rm an}$ ($\tilde\Lambda\approx0.3$). At still larger $\tilde{\Lambda}$ ($\tilde\Lambda\gtrsim1.2$), $L_{\rm CB}$ falls below $C_{\rm an}$, and the sphere switches directly to complete budding, as at $\tilde\Lambda=1.75$.

The fold boundary $L_{\rm fold}$ lies above $L_{\rm CB}$ (Fig.~\ref{fig:phase-diagram}). Between the two, complete budding is lowest in energy but the open-neck state remains metastable, protected by a barrier against neck closure, and in the gray band it is also lower in energy than the pear shape; above $L_{\rm fold}$ it no longer exists, and the neck closes without a barrier [Fig.~\ref{fig:energy-barrier}(a), $\tilde\chi=25$]. At $\tilde\Lambda=0.4$, dissipative dynamics of the shape and composition, derived from $F$ by Onsager's variational principle, confirms the barrier below the fold and the monotonic narrowing of the neck above it~\cite{SM}. The fold of the reduced model, $L_{\rm fold}^{\rm re}$, lies close to $L_{\rm fold}$ (Fig.~\ref{fig:phase-diagram}). At the fold the neck radius is a quarter to a third of the interface width [bottom inset of Fig.~\ref{fig:phase-diagram}], so the fold never enters the regime $w\ll r_n$ of the classical ideal-neck condition. The line tension computed on the vesicle at the fold is nearly independent of $\tilde\Lambda$ for $\tilde\Lambda\le0.2$, although the interface width falls fivefold [top inset of Fig.~\ref{fig:phase-diagram}]~\cite{SM}. It lies well above $\gamma_{\rm ideal}$ because the interface, wider than the neck, is compressed, which steepens its composition gradients; a planar interface at the same $\tilde\chi$ has a line tension close to $\gamma_{\rm ideal}$~\cite{SM}.

We have shown that phase separation alone can drive vesicle budding through a line tension that emerges from a diffuse interface, and that narrow interfaces approach the classical pathway. Because the interface width decreases more slowly than the neck radius, a constricting neck eventually becomes narrower than the interface, and the sharp-interface description no longer applies. The stable open-neck state then ends at a fold bifurcation, where the barrier that protects it vanishes, and for sufficiently wide interfaces it does not exist at all. The fold arises where two crossings of the bending resistance and the interfacial pull merge, and the pull is weakest where the interface width is comparable to the neck radius.

This fold differs from the discontinuous transitions known in sharp-interface theory. There, an energy barrier can separate a weakly curved domain from a bud~\cite{LIPOWSKYR1992BUDDING,JulicherLipowsky1996Shape}, after which the neck closes continuously~\cite{JulicherLipowsky1996Shape}. A difference in Gaussian rigidity instead makes the vesicle jump directly to a closed neck~\cite{JulicherLipowsky1996Shape}, and a finite pressure difference can end the open-neck solutions at a critical ratio of line tension to pressure~\cite{AllainJ-M2006Budding}. None of these involves the width of the boundary, and the fold found here arises at zero pressure difference and equal Gaussian rigidities.

Our calculations are restricted in two respects. They are for a small vesicle, $R_0=100\,\mathrm{nm}$; for a larger vesicle of the same membrane, for example $R_0=1\,\mu\mathrm{m}$, the lowest-energy sequence is qualitatively unchanged and the fold still exists, with neck radius $8.6\,$nm and interface width $30\,$nm~\cite{SM}. They also assume axisymmetric shapes with a single protein-rich domain, whereas phase separation on giant vesicles often produces several domains, each of which can bud~\cite{BaumgartT2003Imaging}. It will thus be interesting to investigate how the competition between such domains on non-axisymmetric vesicles influences the fold and the resulting buds.

\begin{acknowledgments}
This work was supported by the National Key Research and Development Program of China (Grant No.~2025YFA0922902) and the National Natural Science Foundation of China (Grant No.~12474199).
\end{acknowledgments}

\bibliography{reference}

\begin{thebibliography}{40}%
\makeatletter
\providecommand \@ifxundefined [1]{%
 \@ifx{#1\undefined}
}%
\providecommand \@ifnum [1]{%
 \ifnum #1\expandafter \@firstoftwo
 \else \expandafter \@secondoftwo
 \fi
}%
\providecommand \@ifx [1]{%
 \ifx #1\expandafter \@firstoftwo
 \else \expandafter \@secondoftwo
 \fi
}%
\providecommand \natexlab [1]{#1}%
\providecommand \enquote  [1]{``#1''}%
\providecommand \bibnamefont  [1]{#1}%
\providecommand \bibfnamefont [1]{#1}%
\providecommand \citenamefont [1]{#1}%
\providecommand \href@noop [0]{\@secondoftwo}%
\providecommand \href [0]{\begingroup \@sanitize@url \@href}%
\providecommand \@href[1]{\@@startlink{#1}\@@href}%
\providecommand \@@href[1]{\endgroup#1\@@endlink}%
\providecommand \@sanitize@url [0]{\catcode `\\12\catcode `\$12\catcode
  `\&12\catcode `\#12\catcode `\^12\catcode `\_12\catcode `\%12\relax}%
\providecommand \@@startlink[1]{}%
\providecommand \@@endlink[0]{}%
\providecommand \url  [0]{\begingroup\@sanitize@url \@url }%
\providecommand \@url [1]{\endgroup\@href {#1}{\urlprefix }}%
\providecommand \urlprefix  [0]{URL }%
\providecommand \Eprint [0]{\href }%
\providecommand \doibase [0]{https://doi.org/}%
\providecommand \selectlanguage [0]{\@gobble}%
\providecommand \bibinfo  [0]{\@secondoftwo}%
\providecommand \bibfield  [0]{\@secondoftwo}%
\providecommand \translation [1]{[#1]}%
\providecommand \BibitemOpen [0]{}%
\providecommand \bibitemStop [0]{}%
\providecommand \bibitemNoStop [0]{.\EOS\space}%
\providecommand \EOS [0]{\spacefactor3000\relax}%
\providecommand \BibitemShut  [1]{\csname bibitem#1\endcsname}%
\let\auto@bib@innerbib\@empty
\bibitem [{\citenamefont {McMahon}\ and\ \citenamefont
  {Gallop}(2005)}]{McMahonGallop2005Membrane}%
  \BibitemOpen
  \bibfield  {author} {\bibinfo {author} {\bibfnamefont {H.~T.}\ \bibnamefont
  {McMahon}}\ and\ \bibinfo {author} {\bibfnamefont {J.~L.}\ \bibnamefont
  {Gallop}},\ }\href {https://doi.org/10.1038/nature04396} {\bibfield
  {journal} {\bibinfo  {journal} {Nature}\ }\textbf {\bibinfo {volume} {438}},\
  \bibinfo {pages} {590} (\bibinfo {year} {2005})}\BibitemShut {NoStop}%
\bibitem [{\citenamefont {Hurley}\ \emph {et~al.}(2010)\citenamefont {Hurley},
  \citenamefont {Boura}, \citenamefont {Carlson},\ and\ \citenamefont
  {R{\'o}{\.z}ycki}}]{Hurley2010Membrane}%
  \BibitemOpen
  \bibfield  {author} {\bibinfo {author} {\bibfnamefont {J.~H.}\ \bibnamefont
  {Hurley}}, \bibinfo {author} {\bibfnamefont {E.}~\bibnamefont {Boura}},
  \bibinfo {author} {\bibfnamefont {L.-A.}\ \bibnamefont {Carlson}},\ and\
  \bibinfo {author} {\bibfnamefont {B.}~\bibnamefont {R{\'o}{\.z}ycki}},\
  }\href {https://doi.org/10.1016/j.cell.2010.11.030} {\bibfield  {journal}
  {\bibinfo  {journal} {Cell}\ }\textbf {\bibinfo {volume} {143}},\ \bibinfo
  {pages} {875} (\bibinfo {year} {2010})}\BibitemShut {NoStop}%
\bibitem [{\citenamefont {Veatch}\ and\ \citenamefont
  {Keller}(2005)}]{VeatchSL2005Miscibility}%
  \BibitemOpen
  \bibfield  {author} {\bibinfo {author} {\bibfnamefont {S.~L.}\ \bibnamefont
  {Veatch}}\ and\ \bibinfo {author} {\bibfnamefont {S.~L.}\ \bibnamefont
  {Keller}},\ }\href {https://doi.org/10.1103/PhysRevLett.94.148101} {\bibfield
   {journal} {\bibinfo  {journal} {Phys. Rev. Lett.}\ }\textbf {\bibinfo
  {volume} {94}},\ \bibinfo {pages} {148101} (\bibinfo {year}
  {2005})}\BibitemShut {NoStop}%
\bibitem [{\citenamefont {Dragwidge}\ \emph {et~al.}(2024)\citenamefont
  {Dragwidge}, \citenamefont {Wang}, \citenamefont {Brocard}, \citenamefont
  {De~Meyer}, \citenamefont {Hude{\v{c}}ek}, \citenamefont {Eeckhout},
  \citenamefont {Grones}, \citenamefont {Buridan}, \citenamefont {Chambaud},
  \citenamefont {Pejchar} \emph {et~al.}}]{dragwidge2024biomolecular}%
  \BibitemOpen
  \bibfield  {author} {\bibinfo {author} {\bibfnamefont {J.~M.}\ \bibnamefont
  {Dragwidge}}, \bibinfo {author} {\bibfnamefont {Y.}~\bibnamefont {Wang}},
  \bibinfo {author} {\bibfnamefont {L.}~\bibnamefont {Brocard}}, \bibinfo
  {author} {\bibfnamefont {A.}~\bibnamefont {De~Meyer}}, \bibinfo {author}
  {\bibfnamefont {R.}~\bibnamefont {Hude{\v{c}}ek}}, \bibinfo {author}
  {\bibfnamefont {D.}~\bibnamefont {Eeckhout}}, \bibinfo {author}
  {\bibfnamefont {P.}~\bibnamefont {Grones}}, \bibinfo {author} {\bibfnamefont
  {M.}~\bibnamefont {Buridan}}, \bibinfo {author} {\bibfnamefont
  {C.}~\bibnamefont {Chambaud}}, \bibinfo {author} {\bibfnamefont
  {P.}~\bibnamefont {Pejchar}}, \emph {et~al.},\ }\href@noop {} {\bibfield
  {journal} {\bibinfo  {journal} {Nat. Cell Biol.}\ }\textbf {\bibinfo {volume}
  {26}},\ \bibinfo {pages} {438} (\bibinfo {year} {2024})}\BibitemShut
  {NoStop}%
\bibitem [{\citenamefont {Murai}(2024)}]{murai2024transmembrane}%
  \BibitemOpen
  \bibfield  {author} {\bibinfo {author} {\bibfnamefont {T.}~\bibnamefont
  {Murai}},\ }\href@noop {} {\bibfield  {journal} {\bibinfo  {journal} {Eur. J.
  Cell Biol.}\ }\textbf {\bibinfo {volume} {103}},\ \bibinfo {pages} {151413}
  (\bibinfo {year} {2024})}\BibitemShut {NoStop}%
\bibitem [{\citenamefont {Baumgart}\ \emph {et~al.}(2003)\citenamefont
  {Baumgart}, \citenamefont {Hess},\ and\ \citenamefont
  {Webb}}]{BaumgartT2003Imaging}%
  \BibitemOpen
  \bibfield  {author} {\bibinfo {author} {\bibfnamefont {T.}~\bibnamefont
  {Baumgart}}, \bibinfo {author} {\bibfnamefont {S.~T.}\ \bibnamefont {Hess}},\
  and\ \bibinfo {author} {\bibfnamefont {W.~W.}\ \bibnamefont {Webb}},\
  }\href@noop {} {\bibfield  {journal} {\bibinfo  {journal} {Nature}\ }\textbf
  {\bibinfo {volume} {425}},\ \bibinfo {pages} {821} (\bibinfo {year}
  {2003})}\BibitemShut {NoStop}%
\bibitem [{\citenamefont {Stanich}\ \emph {et~al.}(2013)\citenamefont
  {Stanich}, \citenamefont {Honerkamp-Smith}, \citenamefont {Putzel},
  \citenamefont {Warth}, \citenamefont {Lamprecht}, \citenamefont {Mandal},
  \citenamefont {Mann}, \citenamefont {Hua},\ and\ \citenamefont
  {Keller}}]{StanichCynthiaA2013Coarsening}%
  \BibitemOpen
  \bibfield  {author} {\bibinfo {author} {\bibfnamefont {C.~A.}\ \bibnamefont
  {Stanich}}, \bibinfo {author} {\bibfnamefont {A.~R.}\ \bibnamefont
  {Honerkamp-Smith}}, \bibinfo {author} {\bibfnamefont {G.~G.}\ \bibnamefont
  {Putzel}}, \bibinfo {author} {\bibfnamefont {C.~S.}\ \bibnamefont {Warth}},
  \bibinfo {author} {\bibfnamefont {A.~K.}\ \bibnamefont {Lamprecht}}, \bibinfo
  {author} {\bibfnamefont {P.}~\bibnamefont {Mandal}}, \bibinfo {author}
  {\bibfnamefont {E.}~\bibnamefont {Mann}}, \bibinfo {author} {\bibfnamefont
  {T.-A.~D.}\ \bibnamefont {Hua}},\ and\ \bibinfo {author} {\bibfnamefont
  {S.~L.}\ \bibnamefont {Keller}},\ }\href@noop {} {\bibfield  {journal}
  {\bibinfo  {journal} {Biophys. J.}\ }\textbf {\bibinfo {volume} {105}},\
  \bibinfo {pages} {444} (\bibinfo {year} {2013})}\BibitemShut {NoStop}%
\bibitem [{\citenamefont {Lipowsky}(1992)}]{LIPOWSKYR1992BUDDING}%
  \BibitemOpen
  \bibfield  {author} {\bibinfo {author} {\bibfnamefont {R.}~\bibnamefont
  {Lipowsky}},\ }\href@noop {} {\bibfield  {journal} {\bibinfo  {journal} {J.
  Phys. II}\ }\textbf {\bibinfo {volume} {2}},\ \bibinfo {pages} {1825}
  (\bibinfo {year} {1992})}\BibitemShut {NoStop}%
\bibitem [{\citenamefont {J{\"u}licher}\ and\ \citenamefont
  {Lipowsky}(1993)}]{JULICHERF1993DOMAIN-INDUCED}%
  \BibitemOpen
  \bibfield  {author} {\bibinfo {author} {\bibfnamefont {F.}~\bibnamefont
  {J{\"u}licher}}\ and\ \bibinfo {author} {\bibfnamefont {R.}~\bibnamefont
  {Lipowsky}},\ }\href@noop {} {\bibfield  {journal} {\bibinfo  {journal}
  {Phys. Rev. Lett.}\ }\textbf {\bibinfo {volume} {70}},\ \bibinfo {pages}
  {2964} (\bibinfo {year} {1993})}\BibitemShut {NoStop}%
\bibitem [{\citenamefont {Lipowsky}\ and\ \citenamefont
  {Dimova}(2003)}]{LipowskyR2003Domains}%
  \BibitemOpen
  \bibfield  {author} {\bibinfo {author} {\bibfnamefont {R.}~\bibnamefont
  {Lipowsky}}\ and\ \bibinfo {author} {\bibfnamefont {R.}~\bibnamefont
  {Dimova}},\ }\href@noop {} {\bibfield  {journal} {\bibinfo  {journal} {J.
  Phys.: Condens. Matter}\ }\textbf {\bibinfo {volume} {15}},\ \bibinfo {pages}
  {S31} (\bibinfo {year} {2003})}\BibitemShut {NoStop}%
\bibitem [{\citenamefont {Allain}\ and\ \citenamefont
  {Ben~Amar}(2006)}]{AllainJ-M2006Budding}%
  \BibitemOpen
  \bibfield  {author} {\bibinfo {author} {\bibfnamefont {J.-M.}\ \bibnamefont
  {Allain}}\ and\ \bibinfo {author} {\bibfnamefont {M.}~\bibnamefont
  {Ben~Amar}},\ }\href@noop {} {\bibfield  {journal} {\bibinfo  {journal} {Eur.
  Phys. J. E}\ }\textbf {\bibinfo {volume} {20}},\ \bibinfo {pages} {409}
  (\bibinfo {year} {2006})}\BibitemShut {NoStop}%
\bibitem [{\citenamefont {Kuzmin}\ \emph {et~al.}(2005)\citenamefont {Kuzmin},
  \citenamefont {Akimov}, \citenamefont {Chizmadzhev}, \citenamefont
  {Zimmerberg},\ and\ \citenamefont {Cohen}}]{KuzminPI2005Line}%
  \BibitemOpen
  \bibfield  {author} {\bibinfo {author} {\bibfnamefont {P.~I.}\ \bibnamefont
  {Kuzmin}}, \bibinfo {author} {\bibfnamefont {S.~A.}\ \bibnamefont {Akimov}},
  \bibinfo {author} {\bibfnamefont {Y.~A.}\ \bibnamefont {Chizmadzhev}},
  \bibinfo {author} {\bibfnamefont {J.}~\bibnamefont {Zimmerberg}},\ and\
  \bibinfo {author} {\bibfnamefont {F.~S.}\ \bibnamefont {Cohen}},\ }\href@noop
  {} {\bibfield  {journal} {\bibinfo  {journal} {Biophys. J.}\ }\textbf
  {\bibinfo {volume} {88}},\ \bibinfo {pages} {1120} (\bibinfo {year}
  {2005})}\BibitemShut {NoStop}%
\bibitem [{\citenamefont {Parthasarathy}\ \emph {et~al.}(2006)\citenamefont
  {Parthasarathy}, \citenamefont {Yu},\ and\ \citenamefont
  {Groves}}]{ParthasarathyRaghuveer2006Curvature}%
  \BibitemOpen
  \bibfield  {author} {\bibinfo {author} {\bibfnamefont {R.}~\bibnamefont
  {Parthasarathy}}, \bibinfo {author} {\bibfnamefont {C.-H.}\ \bibnamefont
  {Yu}},\ and\ \bibinfo {author} {\bibfnamefont {J.~T.}\ \bibnamefont
  {Groves}},\ }\href@noop {} {\bibfield  {journal} {\bibinfo  {journal}
  {Langmuir}\ }\textbf {\bibinfo {volume} {22}},\ \bibinfo {pages} {5095}
  (\bibinfo {year} {2006})}\BibitemShut {NoStop}%
\bibitem [{\citenamefont {J\"ulicher}\ and\ \citenamefont
  {Lipowsky}(1996)}]{JulicherLipowsky1996Shape}%
  \BibitemOpen
  \bibfield  {author} {\bibinfo {author} {\bibfnamefont {F.}~\bibnamefont
  {J\"ulicher}}\ and\ \bibinfo {author} {\bibfnamefont {R.}~\bibnamefont
  {Lipowsky}},\ }\href {https://doi.org/10.1103/PhysRevE.53.2670} {\bibfield
  {journal} {\bibinfo  {journal} {Phys. Rev. E}\ }\textbf {\bibinfo {volume}
  {53}},\ \bibinfo {pages} {2670} (\bibinfo {year} {1996})}\BibitemShut
  {NoStop}%
\bibitem [{\citenamefont {Honerkamp-Smith}\ \emph {et~al.}(2009)\citenamefont
  {Honerkamp-Smith}, \citenamefont {Veatch},\ and\ \citenamefont
  {Keller}}]{Honerkamp-Smith2009Anintroduction}%
  \BibitemOpen
  \bibfield  {author} {\bibinfo {author} {\bibfnamefont {A.~R.}\ \bibnamefont
  {Honerkamp-Smith}}, \bibinfo {author} {\bibfnamefont {S.~L.}\ \bibnamefont
  {Veatch}},\ and\ \bibinfo {author} {\bibfnamefont {S.~L.}\ \bibnamefont
  {Keller}},\ }\href@noop {} {\bibfield  {journal} {\bibinfo  {journal}
  {Biochim. Biophys. Acta, Biomembr.}\ }\textbf {\bibinfo {volume} {1788}},\
  \bibinfo {pages} {53} (\bibinfo {year} {2009})}\BibitemShut {NoStop}%
\bibitem [{\citenamefont {Wolff}\ \emph {et~al.}(2026)\citenamefont {Wolff},
  \citenamefont {Thalmann}, \citenamefont {Marques}, \citenamefont {Andelman},
  \citenamefont {Diamant},\ and\ \citenamefont {Komura}}]{Wolff2026}%
  \BibitemOpen
  \bibfield  {author} {\bibinfo {author} {\bibfnamefont {J.}~\bibnamefont
  {Wolff}}, \bibinfo {author} {\bibfnamefont {F.}~\bibnamefont {Thalmann}},
  \bibinfo {author} {\bibfnamefont {C.}~\bibnamefont {Marques}}, \bibinfo
  {author} {\bibfnamefont {D.}~\bibnamefont {Andelman}}, \bibinfo {author}
  {\bibfnamefont {H.}~\bibnamefont {Diamant}},\ and\ \bibinfo {author}
  {\bibfnamefont {S.}~\bibnamefont {Komura}},\ }\href@noop {} {\bibfield
  {journal} {\bibinfo  {journal} {arXiv:2609.32951}\ } (\bibinfo {year}
  {2026})}\BibitemShut {NoStop}%
\bibitem [{\citenamefont {Taniguchi}(1996)}]{TaniguchiT1996Shape}%
  \BibitemOpen
  \bibfield  {author} {\bibinfo {author} {\bibfnamefont {T.}~\bibnamefont
  {Taniguchi}},\ }\href {https://doi.org/10.1103/PhysRevLett.76.4444}
  {\bibfield  {journal} {\bibinfo  {journal} {Phys. Rev. Lett.}\ }\textbf
  {\bibinfo {volume} {76}},\ \bibinfo {pages} {4444} (\bibinfo {year}
  {1996})}\BibitemShut {NoStop}%
\bibitem [{\citenamefont {Jiang}\ \emph {et~al.}(2000)\citenamefont {Jiang},
  \citenamefont {Lookman},\ and\ \citenamefont {Saxena}}]{JiangY2000Phase}%
  \BibitemOpen
  \bibfield  {author} {\bibinfo {author} {\bibfnamefont {Y.}~\bibnamefont
  {Jiang}}, \bibinfo {author} {\bibfnamefont {T.}~\bibnamefont {Lookman}},\
  and\ \bibinfo {author} {\bibfnamefont {A.}~\bibnamefont {Saxena}},\ }\href
  {https://doi.org/10.1103/PhysRevE.61.R57} {\bibfield  {journal} {\bibinfo
  {journal} {Phys. Rev. E}\ }\textbf {\bibinfo {volume} {61}},\ \bibinfo
  {pages} {R57} (\bibinfo {year} {2000})}\BibitemShut {NoStop}%
\bibitem [{\citenamefont {Wang}\ and\ \citenamefont
  {Du}(2008)}]{WangX2008Modelling}%
  \BibitemOpen
  \bibfield  {author} {\bibinfo {author} {\bibfnamefont {X.}~\bibnamefont
  {Wang}}\ and\ \bibinfo {author} {\bibfnamefont {Q.}~\bibnamefont {Du}},\
  }\href {https://doi.org/10.1007/s00285-007-0118-2} {\bibfield  {journal}
  {\bibinfo  {journal} {J. Math. Biol.}\ }\textbf {\bibinfo {volume} {56}},\
  \bibinfo {pages} {347} (\bibinfo {year} {2008})}\BibitemShut {NoStop}%
\bibitem [{\citenamefont {Lowengrub}\ \emph {et~al.}(2009)\citenamefont
  {Lowengrub}, \citenamefont {R{\"a}tz},\ and\ \citenamefont
  {Voigt}}]{LowengrubJS2009Phase}%
  \BibitemOpen
  \bibfield  {author} {\bibinfo {author} {\bibfnamefont {J.~S.}\ \bibnamefont
  {Lowengrub}}, \bibinfo {author} {\bibfnamefont {A.}~\bibnamefont
  {R{\"a}tz}},\ and\ \bibinfo {author} {\bibfnamefont {A.}~\bibnamefont
  {Voigt}},\ }\href {https://doi.org/10.1103/PhysRevE.79.031926} {\bibfield
  {journal} {\bibinfo  {journal} {Phys. Rev. E}\ }\textbf {\bibinfo {volume}
  {79}},\ \bibinfo {pages} {031926} (\bibinfo {year} {2009})}\BibitemShut
  {NoStop}%
\bibitem [{\citenamefont {Helfrich}(1973)}]{HelfrichW1973Elastic}%
  \BibitemOpen
  \bibfield  {author} {\bibinfo {author} {\bibfnamefont {W.}~\bibnamefont
  {Helfrich}},\ }\href@noop {} {\bibfield  {journal} {\bibinfo  {journal} {Z.
  Naturforsch. C}\ }\textbf {\bibinfo {volume} {28}},\ \bibinfo {pages} {693}
  (\bibinfo {year} {1973})}\BibitemShut {NoStop}%
\bibitem [{\citenamefont {Cahn}\ and\ \citenamefont
  {Hilliard}(1958)}]{CahnJohnW1958Free}%
  \BibitemOpen
  \bibfield  {author} {\bibinfo {author} {\bibfnamefont {J.~W.}\ \bibnamefont
  {Cahn}}\ and\ \bibinfo {author} {\bibfnamefont {J.~E.}\ \bibnamefont
  {Hilliard}},\ }\href@noop {} {\bibfield  {journal} {\bibinfo  {journal} {J.
  Chem. Phys.}\ }\textbf {\bibinfo {volume} {28}},\ \bibinfo {pages} {258}
  (\bibinfo {year} {1958})}\BibitemShut {NoStop}%
\bibitem [{\citenamefont {Andelman}\ \emph {et~al.}(1992)\citenamefont
  {Andelman}, \citenamefont {Kawakatsu},\ and\ \citenamefont
  {Kawasaki}}]{AndelmanKawakatsuKawasaki1992Equilibrium}%
  \BibitemOpen
  \bibfield  {author} {\bibinfo {author} {\bibfnamefont {D.}~\bibnamefont
  {Andelman}}, \bibinfo {author} {\bibfnamefont {T.}~\bibnamefont
  {Kawakatsu}},\ and\ \bibinfo {author} {\bibfnamefont {K.}~\bibnamefont
  {Kawasaki}},\ }\href {https://doi.org/10.1209/0295-5075/19/1/010} {\bibfield
  {journal} {\bibinfo  {journal} {Europhys. Lett.}\ }\textbf {\bibinfo {volume}
  {19}},\ \bibinfo {pages} {57} (\bibinfo {year} {1992})}\BibitemShut {NoStop}%
\bibitem [{\citenamefont {Seifert}(1993)}]{Seifert1993Curvature}%
  \BibitemOpen
  \bibfield  {author} {\bibinfo {author} {\bibfnamefont {U.}~\bibnamefont
  {Seifert}},\ }\href {https://doi.org/10.1103/PhysRevLett.70.1335} {\bibfield
  {journal} {\bibinfo  {journal} {Phys. Rev. Lett.}\ }\textbf {\bibinfo
  {volume} {70}},\ \bibinfo {pages} {1335} (\bibinfo {year}
  {1993})}\BibitemShut {NoStop}%
\bibitem [{\citenamefont {Flory}(1942)}]{Flory1942Thermodynamics}%
  \BibitemOpen
  \bibfield  {author} {\bibinfo {author} {\bibfnamefont {P.~J.}\ \bibnamefont
  {Flory}},\ }\href {https://doi.org/10.1063/1.1723621} {\bibfield  {journal}
  {\bibinfo  {journal} {J. Chem. Phys.}\ }\textbf {\bibinfo {volume} {10}},\
  \bibinfo {pages} {51} (\bibinfo {year} {1942})}\BibitemShut {NoStop}%
\bibitem [{\citenamefont {Huggins}(1941)}]{Huggins1941Solutions}%
  \BibitemOpen
  \bibfield  {author} {\bibinfo {author} {\bibfnamefont {M.~L.}\ \bibnamefont
  {Huggins}},\ }\href {https://doi.org/10.1063/1.1750930} {\bibfield  {journal}
  {\bibinfo  {journal} {J. Chem. Phys.}\ }\textbf {\bibinfo {volume} {9}},\
  \bibinfo {pages} {440} (\bibinfo {year} {1941})}\BibitemShut {NoStop}%
\bibitem [{\citenamefont {Leibler}\ and\ \citenamefont
  {Andelman}(1987)}]{LeiblerAndelman1987Ordered}%
  \BibitemOpen
  \bibfield  {author} {\bibinfo {author} {\bibfnamefont {S.}~\bibnamefont
  {Leibler}}\ and\ \bibinfo {author} {\bibfnamefont {D.}~\bibnamefont
  {Andelman}},\ }\href {https://doi.org/10.1051/jphys:0198700480110201300}
  {\bibfield  {journal} {\bibinfo  {journal} {J. Phys. (Paris)}\ }\textbf
  {\bibinfo {volume} {48}},\ \bibinfo {pages} {2013} (\bibinfo {year}
  {1987})}\BibitemShut {NoStop}%
\bibitem [{\citenamefont {Baumgart}\ \emph {et~al.}(2005)\citenamefont
  {Baumgart}, \citenamefont {Das}, \citenamefont {Webb},\ and\ \citenamefont
  {Jenkins}}]{BaumgartT2005Membrane}%
  \BibitemOpen
  \bibfield  {author} {\bibinfo {author} {\bibfnamefont {T.}~\bibnamefont
  {Baumgart}}, \bibinfo {author} {\bibfnamefont {S.}~\bibnamefont {Das}},
  \bibinfo {author} {\bibfnamefont {W.~W.}\ \bibnamefont {Webb}},\ and\
  \bibinfo {author} {\bibfnamefont {J.~T.}\ \bibnamefont {Jenkins}},\ }\href
  {https://doi.org/10.1529/biophysj.104.049692} {\bibfield  {journal} {\bibinfo
   {journal} {Biophys. J.}\ }\textbf {\bibinfo {volume} {89}},\ \bibinfo
  {pages} {1067} (\bibinfo {year} {2005})}\BibitemShut {NoStop}%
\bibitem [{\citenamefont {Das}\ \emph {et~al.}(2009)\citenamefont {Das},
  \citenamefont {Jenkins},\ and\ \citenamefont {Baumgart}}]{DasSL2009Neck}%
  \BibitemOpen
  \bibfield  {author} {\bibinfo {author} {\bibfnamefont {S.~L.}\ \bibnamefont
  {Das}}, \bibinfo {author} {\bibfnamefont {J.~T.}\ \bibnamefont {Jenkins}},\
  and\ \bibinfo {author} {\bibfnamefont {T.}~\bibnamefont {Baumgart}},\ }\href
  {https://doi.org/10.1209/0295-5075/86/48003} {\bibfield  {journal} {\bibinfo
  {journal} {EPL}\ }\textbf {\bibinfo {volume} {86}},\ \bibinfo {pages} {48003}
  (\bibinfo {year} {2009})}\BibitemShut {NoStop}%
\bibitem [{SM()}]{SM}%
  \BibitemOpen
  \href@noop {} {}\bibinfo {note} {See Supplemental Material, appended to this article, for the model equations, numerical methods, the
  reduced model, and supporting analyses, which includes
  Refs.~\cite{gao2026,Frank1993shape,Maddocks1987Stability,Korteweg1901,Anderson1998,SaffmanDelbruck1975,Faizi2022}.
  Our code is made available at
  \url{https://github.com/ruima86/diffuse-interface-budding}.}\BibitemShut
  {Stop}%
\bibitem [{\citenamefont {Ou-Yang}\ and\ \citenamefont
  {Helfrich}(1987)}]{OuYangHelfrich1987Instability}%
  \BibitemOpen
  \bibfield  {author} {\bibinfo {author} {\bibfnamefont {Z.-C.}\ \bibnamefont
  {Ou-Yang}}\ and\ \bibinfo {author} {\bibfnamefont {W.}~\bibnamefont
  {Helfrich}},\ }\href {https://doi.org/10.1103/PhysRevLett.59.2486} {\bibfield
   {journal} {\bibinfo  {journal} {Phys. Rev. Lett.}\ }\textbf {\bibinfo
  {volume} {59}},\ \bibinfo {pages} {2486} (\bibinfo {year}
  {1987})}\BibitemShut {NoStop}%
\bibitem [{\citenamefont {Tian}\ \emph {et~al.}(2007)\citenamefont {Tian},
  \citenamefont {Johnson}, \citenamefont {Wang},\ and\ \citenamefont
  {Baumgart}}]{TianA2007Line}%
  \BibitemOpen
  \bibfield  {author} {\bibinfo {author} {\bibfnamefont {A.}~\bibnamefont
  {Tian}}, \bibinfo {author} {\bibfnamefont {C.}~\bibnamefont {Johnson}},
  \bibinfo {author} {\bibfnamefont {W.}~\bibnamefont {Wang}},\ and\ \bibinfo
  {author} {\bibfnamefont {T.}~\bibnamefont {Baumgart}},\ }\href
  {https://doi.org/10.1103/PhysRevLett.98.208102} {\bibfield  {journal}
  {\bibinfo  {journal} {Phys. Rev. Lett.}\ }\textbf {\bibinfo {volume} {98}},\
  \bibinfo {pages} {208102} (\bibinfo {year} {2007})}\BibitemShut {NoStop}%
\bibitem [{\citenamefont {Yang}\ \emph {et~al.}(2017)\citenamefont {Yang},
  \citenamefont {Du},\ and\ \citenamefont {Tu}}]{YangP2017General}%
  \BibitemOpen
  \bibfield  {author} {\bibinfo {author} {\bibfnamefont {P.}~\bibnamefont
  {Yang}}, \bibinfo {author} {\bibfnamefont {Q.}~\bibnamefont {Du}},\ and\
  \bibinfo {author} {\bibfnamefont {Z.-C.}\ \bibnamefont {Tu}},\ }\href
  {https://doi.org/10.1103/PhysRevE.95.042403} {\bibfield  {journal} {\bibinfo
  {journal} {Phys. Rev. E}\ }\textbf {\bibinfo {volume} {95}},\ \bibinfo
  {pages} {042403} (\bibinfo {year} {2017})}\BibitemShut {NoStop}%
\bibitem [{\citenamefont {Gao}\ \emph {et~al.}(2026)\citenamefont {Gao},
  \citenamefont {Sun}, \citenamefont {Ma},\ and\ \citenamefont
  {Mietke}}]{gao2026}%
  \BibitemOpen
  \bibfield  {author} {\bibinfo {author} {\bibfnamefont {D.}~\bibnamefont
  {Gao}}, \bibinfo {author} {\bibfnamefont {H.}~\bibnamefont {Sun}}, \bibinfo
  {author} {\bibfnamefont {R.}~\bibnamefont {Ma}},\ and\ \bibinfo {author}
  {\bibfnamefont {A.}~\bibnamefont {Mietke}},\ }\href
  {https://doi.org/10.1103/jlps-h2qg} {\bibfield  {journal} {\bibinfo
  {journal} {Phys. Rev. Res.}\ }\textbf {\bibinfo {volume} {8}},\ \bibinfo
  {pages} {023046} (\bibinfo {year} {2026})}\BibitemShut {NoStop}%
\bibitem [{\citenamefont {J\"ulicher}\ and\ \citenamefont
  {Seifert}(1994)}]{Frank1993shape}%
  \BibitemOpen
  \bibfield  {author} {\bibinfo {author} {\bibfnamefont {F.}~\bibnamefont
  {J\"ulicher}}\ and\ \bibinfo {author} {\bibfnamefont {U.}~\bibnamefont
  {Seifert}},\ }\href {https://doi.org/10.1103/PhysRevE.49.4728} {\bibfield
  {journal} {\bibinfo  {journal} {Phys. Rev. E}\ }\textbf {\bibinfo {volume}
  {49}},\ \bibinfo {pages} {4728} (\bibinfo {year} {1994})}\BibitemShut
  {NoStop}%
\bibitem [{\citenamefont {Maddocks}(1987)}]{Maddocks1987Stability}%
  \BibitemOpen
  \bibfield  {author} {\bibinfo {author} {\bibfnamefont {J.~H.}\ \bibnamefont
  {Maddocks}},\ }\href {https://doi.org/10.1007/BF00282049} {\bibfield
  {journal} {\bibinfo  {journal} {Arch. Ration. Mech. Anal.}\ }\textbf
  {\bibinfo {volume} {99}},\ \bibinfo {pages} {301} (\bibinfo {year}
  {1987})}\BibitemShut {NoStop}%
\bibitem [{\citenamefont {Korteweg}(1901)}]{Korteweg1901}%
  \BibitemOpen
  \bibfield  {author} {\bibinfo {author} {\bibfnamefont {D.~J.}\ \bibnamefont
  {Korteweg}},\ }\href@noop {} {\bibfield  {journal} {\bibinfo  {journal}
  {Arch. N{\'e}erl. Sci. Exactes Nat., S{\'e}r. II}\ }\textbf {\bibinfo
  {volume} {6}},\ \bibinfo {pages} {1} (\bibinfo {year} {1901})}\BibitemShut
  {NoStop}%
\bibitem [{\citenamefont {Anderson}\ \emph {et~al.}(1998)\citenamefont
  {Anderson}, \citenamefont {McFadden},\ and\ \citenamefont
  {Wheeler}}]{Anderson1998}%
  \BibitemOpen
  \bibfield  {author} {\bibinfo {author} {\bibfnamefont {D.~M.}\ \bibnamefont
  {Anderson}}, \bibinfo {author} {\bibfnamefont {G.~B.}\ \bibnamefont
  {McFadden}},\ and\ \bibinfo {author} {\bibfnamefont {A.~A.}\ \bibnamefont
  {Wheeler}},\ }\href {https://doi.org/10.1146/annurev.fluid.30.1.139}
  {\bibfield  {journal} {\bibinfo  {journal} {Annu. Rev. Fluid Mech.}\ }\textbf
  {\bibinfo {volume} {30}},\ \bibinfo {pages} {139} (\bibinfo {year}
  {1998})}\BibitemShut {NoStop}%
\bibitem [{\citenamefont {Saffman}\ and\ \citenamefont
  {Delbr{\"u}ck}(1975)}]{SaffmanDelbruck1975}%
  \BibitemOpen
  \bibfield  {author} {\bibinfo {author} {\bibfnamefont {P.~G.}\ \bibnamefont
  {Saffman}}\ and\ \bibinfo {author} {\bibfnamefont {M.}~\bibnamefont
  {Delbr{\"u}ck}},\ }\href {https://doi.org/10.1073/pnas.72.8.3111} {\bibfield
  {journal} {\bibinfo  {journal} {Proc. Natl. Acad. Sci. USA}\ }\textbf
  {\bibinfo {volume} {72}},\ \bibinfo {pages} {3111} (\bibinfo {year}
  {1975})}\BibitemShut {NoStop}%
\bibitem [{\citenamefont {Faizi}\ \emph {et~al.}(2022)\citenamefont {Faizi},
  \citenamefont {Dimova},\ and\ \citenamefont {Vlahovska}}]{Faizi2022}%
  \BibitemOpen
  \bibfield  {author} {\bibinfo {author} {\bibfnamefont {H.~A.}\ \bibnamefont
  {Faizi}}, \bibinfo {author} {\bibfnamefont {R.}~\bibnamefont {Dimova}},\ and\
  \bibinfo {author} {\bibfnamefont {P.~M.}\ \bibnamefont {Vlahovska}},\ }\href
  {https://doi.org/10.1016/j.bpj.2022.02.015} {\bibfield  {journal} {\bibinfo
  {journal} {Biophys. J.}\ }\textbf {\bibinfo {volume} {121}},\ \bibinfo
  {pages} {910} (\bibinfo {year} {2022})}\BibitemShut {NoStop}%
\end{thebibliography}%


\begin{thebibliography}{10}%
\makeatletter
\providecommand \@ifxundefined [1]{%
 \@ifx{#1\undefined}
}%
\providecommand \@ifnum [1]{%
 \ifnum #1\expandafter \@firstoftwo
 \else \expandafter \@secondoftwo
 \fi
}%
\providecommand \@ifx [1]{%
 \ifx #1\expandafter \@firstoftwo
 \else \expandafter \@secondoftwo
 \fi
}%
\providecommand \natexlab [1]{#1}%
\providecommand \enquote  [1]{``#1''}%
\providecommand \bibnamefont  [1]{#1}%
\providecommand \bibfnamefont [1]{#1}%
\providecommand \citenamefont [1]{#1}%
\providecommand \href@noop [0]{\@secondoftwo}%
\providecommand \href [0]{\begingroup \@sanitize@url \@href}%
\providecommand \@href[1]{\@@startlink{#1}\@@href}%
\providecommand \@@href[1]{\endgroup#1\@@endlink}%
\providecommand \@sanitize@url [0]{\catcode `\\12\catcode `\$12\catcode
  `\&12\catcode `\#12\catcode `\^12\catcode `\_12\catcode `\%12\relax}%
\providecommand \@@startlink[1]{}%
\providecommand \@@endlink[0]{}%
\providecommand \url  [0]{\begingroup\@sanitize@url \@url }%
\providecommand \@url [1]{\endgroup\@href {#1}{\urlprefix }}%
\providecommand \urlprefix  [0]{URL }%
\providecommand \Eprint [0]{\href }%
\providecommand \doibase [0]{https://doi.org/}%
\providecommand \selectlanguage [0]{\@gobble}%
\providecommand \bibinfo  [0]{\@secondoftwo}%
\providecommand \bibfield  [0]{\@secondoftwo}%
\providecommand \translation [1]{[#1]}%
\providecommand \BibitemOpen [0]{}%
\providecommand \bibitemStop [0]{}%
\providecommand \bibitemNoStop [0]{.\EOS\space}%
\providecommand \EOS [0]{\spacefactor3000\relax}%
\providecommand \BibitemShut  [1]{\csname bibitem#1\endcsname}%
\let\auto@bib@innerbib\@empty
\bibitem [{\citenamefont {Gao}\ \emph {et~al.}(2026)\citenamefont {Gao},
  \citenamefont {Sun}, \citenamefont {Ma},\ and\ \citenamefont
  {Mietke}}]{gao2026}%
  \BibitemOpen
  \bibfield  {author} {\bibinfo {author} {\bibfnamefont {D.}~\bibnamefont
  {Gao}}, \bibinfo {author} {\bibfnamefont {H.}~\bibnamefont {Sun}}, \bibinfo
  {author} {\bibfnamefont {R.}~\bibnamefont {Ma}},\ and\ \bibinfo {author}
  {\bibfnamefont {A.}~\bibnamefont {Mietke}},\ }\bibfield  {title} {\bibinfo
  {title} {Self-organized dynamics and emergent shape spaces of active
  isotropic fluid surfaces},\ }\href {https://doi.org/10.1103/jlps-h2qg}
  {\bibfield  {journal} {\bibinfo  {journal} {Phys. Rev. Res.}\ }\textbf
  {\bibinfo {volume} {8}},\ \bibinfo {pages} {023046} (\bibinfo {year}
  {2026})}\BibitemShut {NoStop}%
\bibitem [{\citenamefont {J\"ulicher}\ and\ \citenamefont
  {Lipowsky}(1996)}]{JulicherLipowsky1996Shape}%
  \BibitemOpen
  \bibfield  {author} {\bibinfo {author} {\bibfnamefont {F.}~\bibnamefont
  {J\"ulicher}}\ and\ \bibinfo {author} {\bibfnamefont {R.}~\bibnamefont
  {Lipowsky}},\ }\bibfield  {title} {\bibinfo {title} {Shape transformations of
  vesicles with intramembrane domains},\ }\href
  {https://doi.org/10.1103/PhysRevE.53.2670} {\bibfield  {journal} {\bibinfo
  {journal} {Phys. Rev. E}\ }\textbf {\bibinfo {volume} {53}},\ \bibinfo
  {pages} {2670} (\bibinfo {year} {1996})}\BibitemShut {NoStop}%
\bibitem [{\citenamefont {Ou-Yang}\ and\ \citenamefont
  {Helfrich}(1987)}]{OuYangHelfrich1987Instability}%
  \BibitemOpen
  \bibfield  {author} {\bibinfo {author} {\bibfnamefont {Z.-C.}\ \bibnamefont
  {Ou-Yang}}\ and\ \bibinfo {author} {\bibfnamefont {W.}~\bibnamefont
  {Helfrich}},\ }\bibfield  {title} {\bibinfo {title} {Instability and
  deformation of a spherical vesicle by pressure},\ }\href
  {https://doi.org/10.1103/PhysRevLett.59.2486} {\bibfield  {journal} {\bibinfo
   {journal} {Phys. Rev. Lett.}\ }\textbf {\bibinfo {volume} {59}},\ \bibinfo
  {pages} {2486} (\bibinfo {year} {1987})}\BibitemShut {NoStop}%
\bibitem [{\citenamefont {J\"ulicher}\ and\ \citenamefont
  {Seifert}(1994)}]{Frank1993shape}%
  \BibitemOpen
  \bibfield  {author} {\bibinfo {author} {\bibfnamefont {F.}~\bibnamefont
  {J\"ulicher}}\ and\ \bibinfo {author} {\bibfnamefont {U.}~\bibnamefont
  {Seifert}},\ }\bibfield  {title} {\bibinfo {title} {Shape equations for
  axisymmetric vesicles: A clarification},\ }\href
  {https://doi.org/10.1103/PhysRevE.49.4728} {\bibfield  {journal} {\bibinfo
  {journal} {Phys. Rev. E}\ }\textbf {\bibinfo {volume} {49}},\ \bibinfo
  {pages} {4728} (\bibinfo {year} {1994})}\BibitemShut {NoStop}%
\bibitem [{\citenamefont {Maddocks}(1987)}]{Maddocks1987Stability}%
  \BibitemOpen
  \bibfield  {author} {\bibinfo {author} {\bibfnamefont {J.~H.}\ \bibnamefont
  {Maddocks}},\ }\bibfield  {title} {\bibinfo {title} {Stability and folds},\
  }\href {https://doi.org/10.1007/BF00282049} {\bibfield  {journal} {\bibinfo
  {journal} {Arch. Ration. Mech. Anal.}\ }\textbf {\bibinfo {volume} {99}},\
  \bibinfo {pages} {301} (\bibinfo {year} {1987})}\BibitemShut {NoStop}%
\bibitem [{\citenamefont {Korteweg}(1901)}]{Korteweg1901}%
  \BibitemOpen
  \bibfield  {author} {\bibinfo {author} {\bibfnamefont {D.~J.}\ \bibnamefont
  {Korteweg}},\ }\bibfield  {title} {\bibinfo {title} {Sur la forme que
  prennent les {\'e}quations du mouvement des fluides si l'on tient compte des
  forces capillaires caus{\'e}es par des variations de densit{\'e}
  consid{\'e}rables mais continues et sur la th{\'e}orie de la capillarit{\'e}
  dans l'hypoth{\`e}se d'une variation continue de la densit{\'e}},\
  }\href@noop {} {\bibfield  {journal} {\bibinfo  {journal} {Arch. N{\'e}erl.
  Sci. Exactes Nat., S{\'e}r. II}\ }\textbf {\bibinfo {volume} {6}},\ \bibinfo
  {pages} {1} (\bibinfo {year} {1901})}\BibitemShut {NoStop}%
\bibitem [{\citenamefont {Anderson}\ \emph {et~al.}(1998)\citenamefont
  {Anderson}, \citenamefont {McFadden},\ and\ \citenamefont
  {Wheeler}}]{Anderson1998}%
  \BibitemOpen
  \bibfield  {author} {\bibinfo {author} {\bibfnamefont {D.~M.}\ \bibnamefont
  {Anderson}}, \bibinfo {author} {\bibfnamefont {G.~B.}\ \bibnamefont
  {McFadden}},\ and\ \bibinfo {author} {\bibfnamefont {A.~A.}\ \bibnamefont
  {Wheeler}},\ }\bibfield  {title} {\bibinfo {title} {Diffuse-interface methods
  in fluid mechanics},\ }\href {https://doi.org/10.1146/annurev.fluid.30.1.139}
  {\bibfield  {journal} {\bibinfo  {journal} {Annu. Rev. Fluid Mech.}\ }\textbf
  {\bibinfo {volume} {30}},\ \bibinfo {pages} {139} (\bibinfo {year}
  {1998})}\BibitemShut {NoStop}%
\bibitem [{\citenamefont {Yang}\ \emph {et~al.}(2017)\citenamefont {Yang},
  \citenamefont {Du},\ and\ \citenamefont {Tu}}]{YangP2017General}%
  \BibitemOpen
  \bibfield  {author} {\bibinfo {author} {\bibfnamefont {P.}~\bibnamefont
  {Yang}}, \bibinfo {author} {\bibfnamefont {Q.}~\bibnamefont {Du}},\ and\
  \bibinfo {author} {\bibfnamefont {Z.-C.}\ \bibnamefont {Tu}},\ }\bibfield
  {title} {\bibinfo {title} {General neck condition for the limit shape of
  budding vesicles},\ }\href {https://doi.org/10.1103/PhysRevE.95.042403}
  {\bibfield  {journal} {\bibinfo  {journal} {Phys. Rev. E}\ }\textbf {\bibinfo
  {volume} {95}},\ \bibinfo {pages} {042403} (\bibinfo {year}
  {2017})}\BibitemShut {NoStop}%
\bibitem [{\citenamefont {Saffman}\ and\ \citenamefont
  {Delbr{\"u}ck}(1975)}]{SaffmanDelbruck1975}%
  \BibitemOpen
  \bibfield  {author} {\bibinfo {author} {\bibfnamefont {P.~G.}\ \bibnamefont
  {Saffman}}\ and\ \bibinfo {author} {\bibfnamefont {M.}~\bibnamefont
  {Delbr{\"u}ck}},\ }\bibfield  {title} {\bibinfo {title} {Brownian motion in
  biological membranes},\ }\href {https://doi.org/10.1073/pnas.72.8.3111}
  {\bibfield  {journal} {\bibinfo  {journal} {Proc. Natl. Acad. Sci. USA}\
  }\textbf {\bibinfo {volume} {72}},\ \bibinfo {pages} {3111} (\bibinfo {year}
  {1975})}\BibitemShut {NoStop}%
\bibitem [{\citenamefont {Faizi}\ \emph {et~al.}(2022)\citenamefont {Faizi},
  \citenamefont {Dimova},\ and\ \citenamefont {Vlahovska}}]{Faizi2022}%
  \BibitemOpen
  \bibfield  {author} {\bibinfo {author} {\bibfnamefont {H.~A.}\ \bibnamefont
  {Faizi}}, \bibinfo {author} {\bibfnamefont {R.}~\bibnamefont {Dimova}},\ and\
  \bibinfo {author} {\bibfnamefont {P.~M.}\ \bibnamefont {Vlahovska}},\
  }\bibfield  {title} {\bibinfo {title} {A vesicle microrheometer for
  high-throughput viscosity measurements of lipid and polymer membranes},\
  }\href {https://doi.org/10.1016/j.bpj.2022.02.015} {\bibfield  {journal}
  {\bibinfo  {journal} {Biophys. J.}\ }\textbf {\bibinfo {volume} {121}},\
  \bibinfo {pages} {910} (\bibinfo {year} {2022})}\BibitemShut {NoStop}%
\end{thebibliography}%

\end{document}


\renewcommand{\theequation}{S\arabic{equation}}
\renewcommand{\thefigure}{S\arabic{figure}}
\renewcommand{\thetable}{S\arabic{table}}
\renewcommand\figurename{Fig.}

\title{\Large Mechanics of vesicle budding with finite interface width: Abrupt neck closure at a fold \\ \large Supplemental Material}
\author{Wenhui Xie}
\affiliation{Department of Physics, College of Physical Science and Technology, Xiamen University, Xiamen 361005, People's Republic of China}
\author{Rui Ma}
\email{ruima@xmu.edu.cn}
\affiliation{Department of Physics, College of Physical Science and Technology, Xiamen University, Xiamen 361005, People's Republic of China}
\affiliation{Fujian Provincial Key Laboratory for Soft Functional Materials Research, Research Institute for Biomimetics and Soft Matter, Xiamen University, Xiamen 361005, People's Republic of China}

\maketitle
{\setlength{\parskip}{0pt}\tableofcontents}
\onecolumngrid
\medskip

\section{Axisymmetric shape equations}
\label{sec:SM-shape}

\subsection{Geometry}

\begin{figure}[tb]
    \centering
    \includegraphics[width=0.45\linewidth]{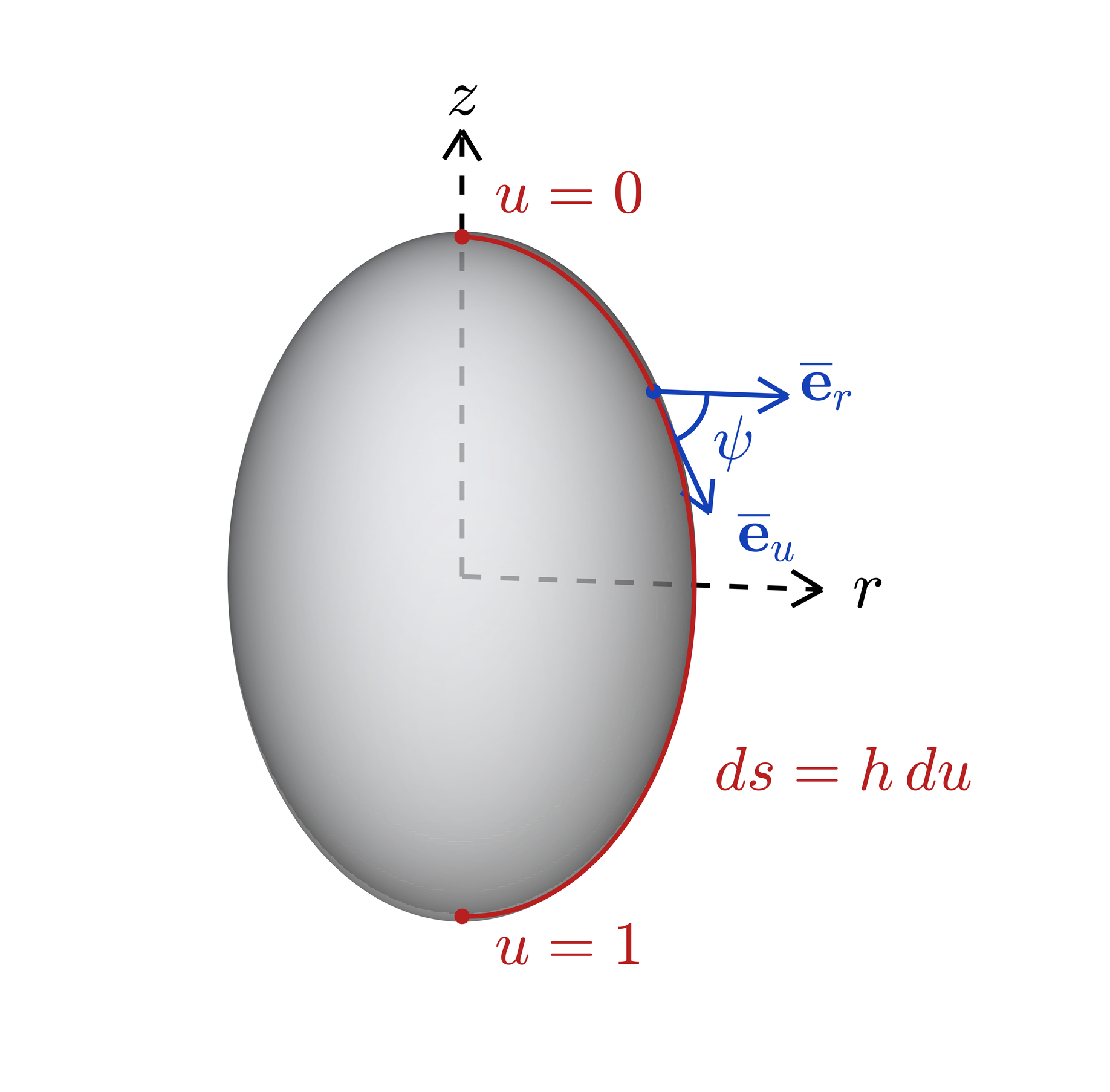}
    \caption{\textbf{Axisymmetric membrane geometry.} The meridional generating curve (red) is parameterized by $u\in[0,1]$, with $u=0$ and $u=1$ at the two poles and meridional line element $ds=h\,du$. The unit vectors $\bar{\mathbf e}_r$ and $\bar{\mathbf e}_u$ point in the radial and meridional directions, respectively, and $\psi$ is the tangent angle between them.}
    \label{fig:SM-geometry}
\end{figure}

An axisymmetric membrane is generated by rotating a meridional curve $(r(u),z(u))$ about the $z$ axis (Fig.~\ref{fig:SM-geometry}), where $u\in[0,1]$ is a coordinate along the meridian and $\varphi\in[0,2\pi)$ is the azimuthal angle. The tangent angle $\psi(u)$ and the metric factor $h>0$ are defined through
\begin{equation}
r'=h\cos\psi,\qquad z'=-h\sin\psi,
\label{eq:SM-geo}
\end{equation}
where a prime denotes $d/du$. The description is invariant under reparameterization of $u$; we fix this freedom by the uniform parameterization of Ref.~\cite{gao2026}, in which $h$ is independent of $u$. The arclength is then $s=hu$, and $h$ equals the total meridional arclength, which is not known in advance and is determined as part of the solution.

We denote by $\bar{\mathbf e}_u$ and $\bar{\mathbf e}_\varphi$ the unit tangent vectors along the meridian and the azimuth, and by $\mathbf n=\bar{\mathbf e}_u\times\bar{\mathbf e}_\varphi$ the outward unit normal. The induced metric is $\mathrm{diag}(h^2,r^2)$, so the surface identity tensor is $\mathbf G=\bar{\mathbf e}_u\otimes\bar{\mathbf e}_u+\bar{\mathbf e}_\varphi\otimes\bar{\mathbf e}_\varphi$, the area element is $dA=hr\,du\,d\varphi$, and for an axisymmetric field $\int f\,dA=2\pi\int_0^1 f\,rh\,du$. The surface gradient and Laplacian of an axisymmetric scalar are $\nabla_\Omega\phi=\bar{\mathbf e}_u\,\phi'/h$ and $\nabla_\Omega^2\phi=(rh)^{-1}(r\phi'/h)'$. The principal curvatures are $\psi'/h$ and $\sin\psi/r$, so that $2H=\psi'/h+\sin\psi/r$; with this sign convention a sphere has $2H=2/R_0>0$.

\subsection{Free energy}
\label{sec:SM-free}

The free energy of the membrane--protein system is
\begin{equation}
F=\int\left(f_\kappa+f_\phi\right)dA
=2\pi\int_0^1\left(f_\kappa+f_\phi\right)rh\,du,
\qquad
f_\kappa=\frac{\kappa}{2}\left(2H\right)^2
=\frac{\kappa}{2}\left(\frac{\psi'}{h}+\frac{\sin\psi}{r}\right)^2,
\label{eq:SM-F}
\end{equation}
where $f_\kappa$ is the Helfrich bending energy density with vanishing spontaneous curvature ($C_0=0$), and the composition free-energy density is
\begin{equation}
f_\phi=\frac{1}{a_p}\left\{\chi\phi(1-\phi)+k_{\mathrm B}T\left[\phi\ln\phi+(1-\phi)\ln(1-\phi)\right]+\Lambda\left|\nabla_\Omega\phi\right|^2\right\},
\qquad
\left|\nabla_\Omega\phi\right|^2=\frac{\phi'^2}{h^2}.
\label{eq:SM-fphi}
\end{equation}
The chemical potential conjugate to the protein area fraction is
\begin{equation}
\mu=a_p\frac{\delta F}{\delta\phi}
=\chi(1-2\phi)+k_{\mathrm B}T\ln\frac{\phi}{1-\phi}-2\Lambda\nabla_\Omega^2\phi .
\label{eq:SM-mu}
\end{equation}
Lengths are scaled by $R_0$, defined through the total area $A=4\pi R_0^2$, and we write $\widetilde\chi=\chi/(k_{\mathrm B}T)$ and $\widetilde\Lambda=\Lambda/(R_0^2k_{\mathrm B}T)$. In units of $k_{\mathrm B}T$, Eqs.~\eqref{eq:SM-F} and~\eqref{eq:SM-fphi} take the form
\begin{equation}
\widetilde F=\frac{F}{k_{\mathrm B}T}
=\frac{R_0^2}{a_p}\int\left\{\frac{\epsilon}{2}\left(2\widetilde H\right)^2
+\widetilde\chi\,\phi(1-\phi)
+\widetilde\Lambda\left|\widetilde\nabla_\Omega\phi\right|^2
+\phi\ln\phi+(1-\phi)\ln(1-\phi)\right\}d\widetilde A,
\qquad
\epsilon=\frac{\kappa a_p}{k_{\mathrm B}TR_0^2},
\label{eq:SM-eps}
\end{equation}
where a tilde denotes a dimensionless quantity: geometric quantities are measured in powers of $R_0$, and the others are defined where they first appear. The two constraints, fixed total area $A$ and fixed protein number $N=a_p^{-1}\int\phi\,dA$, become $\int d\widetilde A=4\pi$ and $\int\phi\,d\widetilde A=4\pi\phi_0$, with $\phi_0=a_pN/A$ the mean protein fraction. No volume constraint is imposed, i.e., the pressure difference vanishes, as for the freely adjustable volume of Ref.~\cite{JulicherLipowsky1996Shape}. Multiplying a functional by a constant leaves its stationary points and their stability unchanged. Stationary states and their stability therefore depend only on the four parameters $(\epsilon,\widetilde\chi,\widetilde\Lambda,\phi_0)$.

The parameter values are listed in Table~\ref{tab:SM-parameters}. With $\kappa=20k_{\mathrm B}T$, $R_0=100\,$nm and $a_p=100\,$nm$^2$, one has $\epsilon=0.2$ and $R_0^2/a_p=100$. The parameter $\epsilon$ compares the two energy scales of the model. A curvature $1/\ell$ costs a bending energy density of order $\kappa/\ell^2$, while the mixing free-energy density is of order $k_{\mathrm B}T/a_p$; the two are equal at $\ell_\kappa=(\kappa a_p/k_{\mathrm B}T)^{1/2}$, so that $\epsilon=(\ell_\kappa/R_0)^2$. For the present parameters $\ell_\kappa=(20\times100)^{1/2}\,\mathrm{nm}\approx45\,$nm. A small $\epsilon$, i.e., a vesicle large compared with $\ell_\kappa$, means that the composition dominates and the membrane is readily deformed by phase separation; a large $\epsilon$ means that the bending rigidity dominates. A larger vesicle at fixed $\kappa$ and $a_p$ has a smaller $\epsilon$ and is not described by the solutions computed here; Sec.~\ref{sec:SM-larger} treats one such case.

\begin{table}[tb]
\begin{ruledtabular}
\begin{tabular}{lll}
Symbol & Meaning & Value/definition \\
\hline
$\kappa$ & Bending rigidity & $20k_{\mathrm B}T$ \\
$R_0$ & Vesicle radius & $100\,\mathrm{nm}$ \\
$A$ & Total membrane area & $4\pi R_0^2$ \\
$p$ & Pressure difference & $0$ \\
$a_p$ & Area per unit (complex or cluster) & $100\,\mathrm{nm}^2$ \\
$\phi_0$ & Mean protein area fraction & $0.2$ \\
$\widetilde\chi$ & Interaction strength & $\chi/(k_{\mathrm B}T)$ \\
$\widetilde\Lambda$ & Gradient coefficient & $\Lambda/(R_0^2k_{\mathrm B}T)$ \\
$\epsilon$ & Bending/mixing ratio & $\kappa a_p/(k_{\mathrm B}TR_0^2)=0.2$ ($0.002$ in Sec.~\ref{sec:SM-larger}) \\
$\widetilde F$ & Vesicle energy, landscape, barrier & $F/(k_{\mathrm B}T)$ \\
$\widetilde r_n$ & Neck radius & $r_n/R_0$ \\
$\widetilde w$ & Interface width & $w/R_0$ \\
$\widetilde\gamma$ & Line tension & $\gamma R_0/(k_{\mathrm B}T)$ \\
\end{tabular}
\end{ruledtabular}
\caption{\textbf{Parameters and dimensionless quantities.} Values used in the main text and in this Supplemental Material.}
\label{tab:SM-parameters}
\end{table}

The Flory--Huggins form in Eq.~\eqref{eq:SM-fphi} assigns the same molecular area $a_p$ to protein and lipid, the usual lattice-gas idealization; the critical point of the local free energy $g(\phi)=\chi\phi(1-\phi)+k_{\mathrm B}T[\phi\ln\phi+(1-\phi)\ln(1-\phi)]$ therefore lies at $\phi=0.5$, $\widetilde\chi=2$. At $\phi_0=0.2$, coexistence sets in at $\widetilde\chi=2.31$ and the spinodal is reached at $\widetilde\chi=3.125$. The main text explores $\widetilde\chi\approx3$--$80$; its lower end, where the deformed branches set in near $D_{\rm co}$ and $C_{\rm an}$, is a shallow near-spinodal quench, whereas the budding and fold boundaries lie at $\widetilde\chi\gtrsim5.5$, deep in the two-phase region.

\subsection{Constrained variation and shape equations}

We introduce a constant Lagrange multiplier $\lambda$ for the area, a constant multiplier $\mu$ for the protein number (entering as $-\mu N$), and multiplier fields $\alpha(u)$ and $\beta(u)$ that enforce Eq.~\eqref{eq:SM-geo}. With $f=f_\kappa+f_\phi$ and $\sigma\equiv\lambda-\mu\phi/a_p$, the constrained functional is $2\pi\int_0^1\mathcal L\,du$ with
\begin{equation}
\mathcal L=rh\,f+r\sigma\left(r'\cos\psi-z'\sin\psi\right)+\alpha\left(r'-h\cos\psi\right)+\beta\left(z'+h\sin\psi\right).
\label{eq:SM-lagrangian}
\end{equation}
On the constraint surface $r'\cos\psi-z'\sin\psi=h$, so the second term equals $\sigma$ times the area density $rh$. Writing it literally as $rh\,\sigma$, i.e., varying $F+\lambda A-\mu N$ directly, yields the same equations in terms of the shifted multipliers $\alpha_d=\alpha+r\sigma\cos\psi$ and $\beta_d=\beta-r\sigma\sin\psi$, which satisfy $\alpha_d'=hf+rh\,\partial_rf+h\sigma$ and $\beta_d'=0$. Since $r=0$ at the poles, the shift does not affect the boundary values of $\alpha$ and $\beta$.

Variations of Eq.~\eqref{eq:SM-lagrangian} with respect to $\psi$, $r$, $z$, and $\phi$, combined with Eq.~\eqref{eq:SM-geo}, give
\begin{align}
\psi''&=\frac{h^2\sin\psi\cos\psi}{r^2}+\frac{h^2\left(\alpha\sin\psi+\beta\cos\psi\right)}{\kappa r}-\frac{h\psi'\cos\psi}{r},
\label{eq:SM-psi}\\
\alpha'&=\frac{\kappa\psi'^2}{2h}-\frac{\kappa h\sin^2\psi}{2r^2}+hf_\phi+\sigma\left(h\sin^2\psi+r\psi'\sin\psi\right)+\frac{r\mu\phi'\cos\psi}{a_p},
\label{eq:SM-alpha}\\
\beta'&=\sigma\left(h\sin\psi\cos\psi+r\psi'\cos\psi\right)-\frac{r\mu\phi'\sin\psi}{a_p},
\label{eq:SM-beta}\\
\phi''&=\frac{h^2}{2\Lambda}\left[\chi(1-2\phi)+k_{\mathrm B}T\ln\frac{\phi}{1-\phi}-\mu\right]-\frac{h\phi'\cos\psi}{r}.
\label{eq:SM-phi}
\end{align}
Equation~\eqref{eq:SM-phi} is Eq.~\eqref{eq:SM-mu} with $\mu$ constant, and Eq.~\eqref{eq:SM-beta} integrates to $\beta=r\sigma\sin\psi+\text{const}$. For uniform $\phi$ they reduce to the axisymmetric form of the general shape equation of Ou-Yang and Helfrich~\cite{OuYangHelfrich1987Instability}. Variations with respect to $\alpha$ and $\beta$ return Eq.~\eqref{eq:SM-geo}. The global constraints are imposed through the cumulative area and protein content,
\begin{equation}
\mathcal A'=hr,\qquad \Phi'=hr\phi,
\label{eq:SM-AP}
\end{equation}
with $\mathcal A(0)=\Phi(0)=0$, $\mathcal A(1)=\mathcal A_0\equiv A/(2\pi)=2R_0^2$, and $\Phi(1)=\Phi_0\equiv\phi_0\mathcal A_0$. The multipliers $\lambda$ and $\mu$ and the arclength $h$ are unknown constants.

Variation with respect to the constant $h$ gives $\int_0^1\partial\mathcal L/\partial h\,du=0$. Because $\mathcal L$ does not depend explicitly on $u$ and is homogeneous of degree one in $(h,\psi',\phi',r',z')$, the quantity $\partial\mathcal L/\partial h=-\mathcal H/h$, where $\mathcal H$ is the associated Hamiltonian, is constant along solutions of Eqs.~\eqref{eq:SM-geo}--\eqref{eq:SM-phi}~\cite{Frank1993shape}. The integral condition is thus equivalent to the pointwise condition
\begin{equation}
\frac{\partial\mathcal L}{\partial h}
=\frac{\kappa r}{2}\left(\frac{\sin^2\psi}{r^2}-\frac{\psi'^2}{h^2}\right)
+\frac{r}{a_p}\left\{\chi\phi(1-\phi)+k_{\mathrm B}T\left[\phi\ln\phi+(1-\phi)\ln(1-\phi)\right]-\frac{\Lambda\phi'^2}{h^2}\right\}
-\alpha\cos\psi+\beta\sin\psi=0,
\label{eq:SM-hcond}
\end{equation}
which needs to be imposed at a single point. At the pole $u=0$, where $r=0$, $\psi=0$, and the curvatures and $\phi'$ remain finite, Eq.~\eqref{eq:SM-hcond} reduces to $\alpha(0)=0$.

For every $\widetilde\chi$, the uniform sphere $\psi=\pi u$, $r=R_0\sin\pi u$, $z=R_0\cos\pi u$, $h=\pi R_0$, $\phi=\phi_0$ solves Eqs.~\eqref{eq:SM-geo}--\eqref{eq:SM-hcond} with
\begin{equation}
\begin{gathered}
\mu=\chi(1-2\phi_0)+k_{\mathrm B}T\ln\frac{\phi_0}{1-\phi_0},\qquad
\lambda=-\frac{\chi\phi_0^2+k_{\mathrm B}T\ln(1-\phi_0)}{a_p},\\
\alpha=-R_0\sigma_0\sin\psi\cos\psi,\qquad
\beta=R_0\sigma_0\sin^2\psi,
\end{gathered}
\label{eq:SM-sphere}
\end{equation}
where $\sigma_0=\lambda-\mu\phi_0/a_p=-a_p^{-1}\{\chi\phi_0(1-\phi_0)+k_{\mathrm B}T[\phi_0\ln\phi_0+(1-\phi_0)\ln(1-\phi_0)]\}$.

\subsection{Boundary conditions}

The boundary conditions are listed in Table~\ref{tab:SM-bc}. The meridian closes on the symmetry axis, $r(0)=r(1)=0$, and smoothness of the surface at the poles requires $\psi(0)=0$ and $\psi(1)=\pi$. Regularity of the $\phi'\cos\psi/r$ term in Eq.~\eqref{eq:SM-phi} requires $\phi'=0$ at both poles. The natural boundary terms associated with $\psi$ and $\phi$, $[rh\,\partial f/\partial\psi'\,\delta\psi]_0^1$ and $[rh\,\partial f/\partial\phi'\,\delta\phi]_0^1$, vanish identically because $r=0$ at the poles. The coordinate $z$ enters only through $z'$, so a rigid translation along the axis leaves all equations unchanged; we remove it by the gauge $z(0)+z(1)=0$. The natural boundary term of $z$, $[(\beta-r\sigma\sin\psi)\,\delta z]_0^1$, then vanishes for $\delta z(1)=-\delta z(0)$ only if $\beta(0)+\beta(1)=0$. Because $\beta-r\sigma\sin\psi$ is constant, this condition implies $\beta(0)=\beta(1)=0$, which is also required for regularity of the $\beta\cos\psi/r$ term in Eq.~\eqref{eq:SM-psi}. Finally, $\alpha(0)=0$ is the $h$-condition, Eq.~\eqref{eq:SM-hcond}, evaluated at the pole.

In the numerical formulation, $\lambda$ is carried as a state variable with $\lambda'=0$ and the unknown initial value $\lambda(0)=\lambda_0$. The system then consists of the first-order equations for $\alpha$, $\beta$, $\lambda$, $\mathcal A$, $\Phi$, $r$, and $z$ and the second-order equations for $\psi$ and $\phi$, of total order 11, together with the three unknown constants $h$, $\mu$, and $\lambda_0$. These 14 unknowns are fixed by the 14 conditions in Table~\ref{tab:SM-bc}.

\begin{table}[tb]
\begin{ruledtabular}
\begin{tabular}{llll}
 & $u=0$ & $u=1$ & Origin \\
\hline
$\psi$ & $0$ & $\pi$ & Regularity at the poles \\
$r$ & $0$ & $0$ & Closed surface \\
$\phi'$ & $0$ & $0$ & Regularity at the poles \\
$\lambda$ & $\lambda_0$ & -- & Unknown area multiplier \\
$\mathcal A$ & $0$ & $\mathcal A_0$ & Area constraint \\
$\Phi$ & $0$ & $\Phi_0$ & Protein-number constraint \\
$\alpha$ & $0$ & -- & $h$-condition, Eq.~\eqref{eq:SM-hcond} \\
$\beta$ & \multicolumn{2}{l}{$\beta(0)+\beta(1)=0$} & Natural boundary condition for $z$ \\
$z$ & \multicolumn{2}{l}{$z(0)+z(1)=0$} & Translation gauge \\
\end{tabular}
\end{ruledtabular}
\caption{\textbf{Boundary conditions.} Conditions imposed on the stationary equations, Eqs.~\eqref{eq:SM-geo}--\eqref{eq:SM-AP}, with $\lambda'=0$. A dash indicates that no condition is imposed at that endpoint. Here $\mathcal A_0=2R_0^2$ and $\Phi_0=\phi_0\mathcal A_0$.}
\label{tab:SM-bc}
\end{table}

\subsection{Numerical continuation, stability, and entropy regularization}
\label{sec:SM-numerics}

Stationary branches are traced by numerical continuation of the boundary-value problem in $\widetilde\chi$ at fixed $\widetilde\Lambda$ and $\phi_0=0.2$, starting from the uniform sphere, Eq.~\eqref{eq:SM-sphere}. At each step $\widetilde\chi$ is changed by a small increment and the problem is solved again with the previous solution as the initial guess. This continuation fails near a fold of the branch in $\widetilde\chi$. There the pole-to-pole height $z(0)-z(1)$ is prescribed instead, as an additional boundary condition, and stepped in the same way, with $\widetilde\chi$ an unknown parameter; once the fold is passed, continuation in $\widetilde\chi$ resumes. A branch at a new $\widetilde\Lambda$ is obtained from a computed branch by stepping $\widetilde\Lambda$ at fixed $\widetilde\chi$, starting from a prolate state so that no fold is crossed. The boundary-value problem is solved with MATLAB's \texttt{bvp5c} (relative tolerance $10^{-3}$, absolute tolerance $10^{-8}$), with the poles placed at $r=10^{-5}R_0$ instead of $r=0$.

Stability refers to axisymmetric perturbations that preserve $A$ and $N$ and is assigned by exchange of stability at folds~\cite{Maddocks1987Stability}. The uniform sphere is linearly stable below $C_{\rm an}$ and unstable above it (Sec.~\ref{sec:SM-sphere}), and the deformed branch bifurcates from it at $C_{\rm an}$. For small $\widetilde{\Lambda}$ the bifurcation is subcritical, and the branch leaves toward $\widetilde\chi<\widetilde\chi_{\rm an}$ with one unstable direction; for large $\widetilde{\Lambda}$, where $D_{\rm co}$ and $C_{\rm an}$ coincide, it is supercritical, and the branch leaves toward $\widetilde\chi>\widetilde\chi_{\rm an}$ and is stable. In the absence of further branch points, the number of unstable directions changes by one at each simple fold. Counting folds along each branch from the sphere thus assigns the stable (solid) and unstable (dotted) portions shown in Fig.~1 of the main text and in Secs.~\ref{sec:SM-dcocan}--\ref{sec:SM-foldend}. At $\widetilde\Lambda=0.4$ this assignment is confirmed by time integration of the dissipative dynamics of Sec.~\ref{sec:SM-dynamics}.

The derivative $k_{\mathrm B}T\ln[\phi/(1-\phi)]$ of the entropic term $(k_{\mathrm B}T/a_p)[\phi\ln\phi+(1-\phi)\ln(1-\phi)]$, which enters Eq.~\eqref{eq:SM-phi}, diverges as $\phi\to0$ or $\phi\to1$ and makes the shape equations numerically stiff. For $\phi<\delta$ or $\phi>1-\delta$, with $\delta=10^{-4}$, the entropic term is therefore replaced by its Taylor expansion through fourth order about $\phi=\delta$ or $\phi=1-\delta$, respectively. Deep in the two-phase region the protein-poor phase lies inside this window. Repeating the calculations with $\delta=10^{-5}$ and $10^{-6}$ changes the fold location by less than $0.1\%$ and the barrier height by less than $0.5\%$ (Table~\ref{tab:SM-entropy-cutoff}), so the results are insensitive to the regularization.

\begin{table}[tb]
\begin{ruledtabular}
\begin{tabular}{ccccccc}
& \multicolumn{2}{c}{$\widetilde\Lambda=0.15$}
& \multicolumn{2}{c}{$\widetilde\Lambda=0.30$}
& \multicolumn{2}{c}{$\widetilde\Lambda=0.36$} \\
$\delta$
& $\widetilde\chi_c$ & $\Delta\widetilde F$
& $\widetilde\chi_c$ & $\Delta\widetilde F$
& $\widetilde\chi_c$ & $\Delta\widetilde F$ \\
\hline
$10^{-4}$ & $21.70$ & $2.739$ & $11.57$ & $2.235$ & $10.01$ & $0.356$ \\
$10^{-5}$ & $21.72$ & $2.750$ & $11.58$ & $2.235$ & $10.01$ & $0.356$ \\
$10^{-6}$ & $21.72$ & $2.750$ & $11.57$ & $2.235$ & $10.01$ & $0.356$ \\
\end{tabular}
\end{ruledtabular}
\caption{\textbf{Convergence with respect to the entropy cutoff $\boldsymbol{\delta}$.} The fold location $\widetilde\chi_c$ is reported at the indicated $\widetilde\Lambda$. For $\widetilde\Lambda=0.15$, $0.30$, and $0.36$, the full-model barrier height $\Delta\widetilde F$ is evaluated at $\widetilde\chi=18$, $10.5$, and $9.75$, respectively. All entries are dimensionless.}
\label{tab:SM-entropy-cutoff}
\end{table}

\section{Stability of the uniform sphere}
\label{sec:SM-sphere}

We determine the stability of the uniform sphere of radius $R_0$ and protein fraction $\phi_0$ at fixed area $A=4\pi R_0^2$ and fixed protein number $N=4\pi R_0^2\phi_0/a_p$. Stationary states are critical points of the constrained functional underlying Eq.~\eqref{eq:SM-lagrangian} (no volume constraint),
\begin{equation}
\mathcal G=F+\int_\Omega\Big(\lambda-\frac{\mu\phi}{a_p}\Big)\,dA,
\label{eq:SM-G}
\end{equation}
where $F$ is given by Eq.~\eqref{eq:SM-F}. We write the protein free-energy density of Eq.~\eqref{eq:SM-fphi} as $a_pf_\phi=g(\phi)+\Lambda|\nabla_\Omega\phi|^2$, with $g(\phi)=k_{\mathrm B}T[\phi\ln\phi+(1-\phi)\ln(1-\phi)]+\chi\phi(1-\phi)$. In spherical coordinates, axisymmetric perturbations of small amplitude $\eta$ read
\begin{equation}
R(\theta)=R_0\Big[1+\eta\sum_{l\ge1}a_lY_{l0}(\theta)\Big],
\qquad
\phi(\theta)=\phi_0+\eta\sum_{l\ge1}b_lY_{l0}(\theta),
\label{eq:SM-sphere-pert}
\end{equation}
with $Y_{l0}=\sqrt{(2l+1)/4\pi}\,P_l(\cos\theta)$ normalized on the unit sphere. Uniform ($l=0$) perturbations are excluded by the two constraints. Because $\int Y_{l0}\,d\Omega=0$ for $l\ge1$, $\mathcal G$ has no $O(\eta)$ term.

The multipliers follow from stationarity of the uniform sphere under uniform changes of $\phi_0$ and $R_0$. The first condition, $\partial\mathcal G/\partial\phi_0=0$, gives $\mu=g'(\phi_0)=\chi(1-2\phi_0)+k_{\mathrm B}T\ln[\phi_0/(1-\phi_0)]$, consistent with Eq.~\eqref{eq:SM-mu}. The second, $\partial\mathcal G/\partial R_0=8\pi R_0\Sigma=0$ with $\Sigma\equiv\lambda+[g(\phi_0)-\mu\phi_0]/a_p$, makes the effective tension vanish, $\lambda=[\phi_0g'(\phi_0)-g(\phi_0)]/a_p=-[\chi\phi_0^2+k_{\mathrm B}T\ln(1-\phi_0)]/a_p$. The latter holds because at $C_0=0$ the bending energy $8\pi\kappa$ of a sphere is independent of $R_0$, so in the absence of a pressure difference nothing balances a nonzero tension. With these multipliers, the $O(\eta^2)$ term of $\mathcal G$ is the second variation of $F$ on the constraint surface:
\begin{equation}
\mathcal G=\mathcal G_{\rm sph}+\eta^2\sum_{l\ge1}\bigg\{\frac{\kappa}{2}(l-1)l(l+1)(l+2)\,a_l^2
+\frac{R_0^2}{2a_p}\Big[g''(\phi_0)+\frac{2\Lambda\,l(l+1)}{R_0^2}\Big]b_l^2\bigg\}+O(\eta^3),
\label{eq:SM-sphere-G2}
\end{equation}
where $\mathcal G_{\rm sph}$ is the value of $\mathcal G$ at the uniform sphere.

With $g''(\phi_0)=k_{\mathrm B}T/[\phi_0(1-\phi_0)]-2\chi$, the composition coefficient vanishes at
\begin{equation}
\widetilde\chi_l=\widetilde\Lambda\,l(l+1)+\frac{1}{2\phi_0(1-\phi_0)}.
\end{equation}
Because $\widetilde\chi_l$ increases with $l$ and $l=0$ is excluded by protein conservation, the $l=1$ composition mode, which enriches one hemisphere in protein, becomes soft first, at
\begin{equation}
\widetilde\chi_{\rm an}=2\widetilde\Lambda+\frac{1}{2\phi_0(1-\phi_0)}.
\label{eq:SM-chi-an}
\end{equation}
Equation~\eqref{eq:SM-chi-an} is the boundary $C_{\rm an}$ quoted in the caption of Fig.~3 of the main text.

Both $\mathcal G$ and the uniform sphere are invariant under rotations, so the Hessian of $\mathcal G$ at the sphere commutes with rotations. Shape and composition perturbations of degree $l$ each transform under the same $(2l+1)$-dimensional irreducible representation. By Schur's lemma the Hessian therefore does not mix different $l$, and it acts on every pair $(a_{lm},b_{lm})$ through the same $2\times2$ matrix, independent of $m$. The coefficients in Eq.~\eqref{eq:SM-sphere-G2}, and hence $\widetilde\chi_{\rm an}$, hold for all $m$.

For $\widetilde\chi<\widetilde\chi_{\rm an}$ every coefficient in Eq.~\eqref{eq:SM-sphere-G2} is positive apart from the $l=1$ shape coefficient, which vanishes because this mode is a rigid translation along the symmetry axis, so the uniform sphere is linearly stable. It loses stability at $C_{\rm an}$, where the deformed branches bifurcate from it, and anchors the stability assignment along those branches described in Sec.~\ref{sec:SM-numerics}.

\section{Complete-budding reference energy}
\label{sec:SM-CB}

The reference labeled Complete bud in Fig.~1(a),(b) of the main text, the zero of energy there, is not a stationary branch of the boundary-value problem. It is the energy of the complete-budding limit shape: two spheres joined at a closed neck of vanishing radius, with radii $R_1$ and $R_2$ and uniform protein fractions $\phi_1$ and $\phi_2$. The limit shape has the same topology as every other state compared in Fig.~1 of the main text, so the omitted Gaussian-curvature term contributes the same constant to all of them and cancels from every energy difference. The label Complete bud refers to this limit shape and not to two physically separated vesicles.

The two spheres share the total membrane area and the total protein number,
\begin{equation}
4\pi\left(R_1^2+R_2^2\right)=A,
\qquad
4\pi\left(R_1^2\phi_1+R_2^2\phi_2\right)=\phi_0A,
\label{eq:SM-CB-constraints}
\end{equation}
and no volume constraint is imposed. Each sphere has the bending energy $8\pi\kappa$, independent of its radius. Because the protein fraction is uniform on each sphere, the square-gradient term vanishes. With the local free energy $g(\phi)=\chi\phi(1-\phi)+k_{\mathrm B}T[\phi\ln\phi+(1-\phi)\ln(1-\phi)]$ per unit, regularized for $\phi<10^{-4}$ and $\phi>1-10^{-4}$ exactly as in the stationary equations (Sec.~\ref{sec:SM-numerics}), the energy of the limit shape is
\begin{equation}
\mathcal F_{\rm CB}(R_1,R_2,\phi_1,\phi_2;\chi)
=16\pi\kappa+\frac{4\pi}{a_p}\left[R_1^2\,g(\phi_1)+R_2^2\,g(\phi_2)\right],
\end{equation}
and the reference energy is its minimum subject to Eq.~\eqref{eq:SM-CB-constraints},
\begin{equation}
F_{\rm CB}(\chi)=\min_{R_1,R_2,\phi_1,\phi_2}\mathcal F_{\rm CB}(R_1,R_2,\phi_1,\phi_2;\chi).
\end{equation}
It does not depend on $\Lambda$, so the same $F_{\rm CB}(\chi)$ is used for all $\widetilde\Lambda$.

\begin{figure}[tb]
    \centering
    \includegraphics[width=0.9\linewidth]{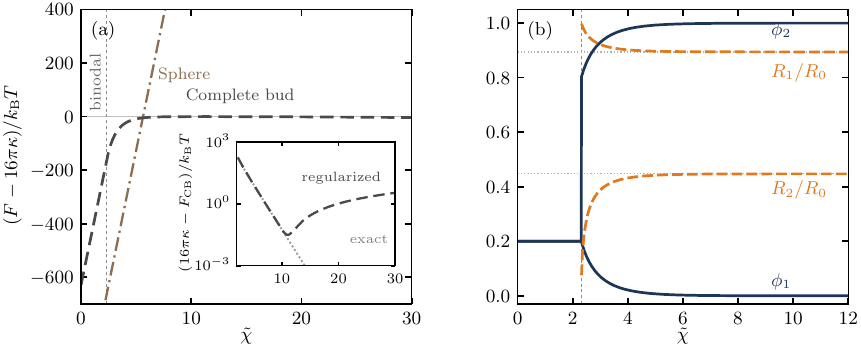}
    \caption{\textbf{Complete-budding reference energy.} (a) $(F-16\pi\kappa)/k_{\rm B}T$ of the complete-budding limit shape (dashed, Complete bud) and of the uniform sphere (brown dash-dotted, Sphere) versus $\widetilde\chi$ at $\phi_0=0.2$; vertical dotted line, binodal at $\widetilde\chi=2.31$. Inset: $(16\pi\kappa-F_{\rm CB})/k_{\rm B}T$ on a logarithmic scale, with the regularized entropy used for all energies (dashed) and with the exact entropy (dotted). (b) Protein fractions $\phi_1$, $\phi_2$ (solid) and radii $R_1/R_0$, $R_2/R_0$ (dashed) of the two spheres; gray dotted lines, $\sqrt{1-\phi_0}$ and $\sqrt{\phi_0}$. Below the binodal both spheres have $\phi=\phi_0$ and their radii are not fixed by the minimization.}
    \label{fig:SM-FCB}
\end{figure}

Two limits are useful. At sufficiently small $\chi$ the minimum has a homogeneous composition, $\phi_1=\phi_2=\phi_0$ [Fig.~\ref{fig:SM-FCB}(b), left of the binodal], and $F_{\rm CB}=16\pi\kappa+(A/a_p)\,g(\phi_0)$. At large $\chi$ the two spheres approach the pure phases, $\phi_1\to0$ and $\phi_2\to1$, where $g$ vanishes. Then $F_{\rm CB}\to16\pi\kappa$ [Fig.~\ref{fig:SM-FCB}(a)], the bending energy of two spheres, and Eq.~\eqref{eq:SM-CB-constraints} gives the radii $R_1=\sqrt{1-\phi_0}\,R_0$ and $R_2=\sqrt{\phi_0}\,R_0$ [Fig.~\ref{fig:SM-FCB}(b)]. With the regularized entropy the protein-poor fraction becomes slightly negative for $\widetilde\chi\gtrsim11$ and $F_{\rm CB}$ falls below $16\pi\kappa$, by $1.2\,k_{\mathrm B}T$ at $\widetilde\chi=21$ [inset of Fig.~\ref{fig:SM-FCB}(a)]; the protein-poor phase of the stationary branches carries the same regularization, so the offset cancels from $F-F_{\rm CB}$. The boundary $L_{\mathrm{CB}}$ of Fig.~3 of the main text is the locus at which the energy of the stationary branch equals $F_{\rm CB}(\chi)$.

\section{Line-tension formula}
\label{sec:SM-linetension}
The equilibrium surface stress arising from the composition free energy, the two-dimensional form of the Korteweg stress of diffuse-interface theory~\cite{Korteweg1901,Anderson1998}, is
\begin{equation}
\bm{\sigma}_{\mathrm{eq}}^{\phi}
=
\left(
f_\phi-\frac{\mu\phi}{a_p}
\right)\mathbf{G}
-
\frac{2\Lambda}{a_p}
\nabla_\Omega\phi\otimes\nabla_\Omega\phi,
\end{equation}
where $f_\phi$ is the composition free-energy density of Eq.~\eqref{eq:SM-fphi}, $\mu$ is the chemical potential of Eq.~\eqref{eq:SM-mu}, $\nabla_\Omega$ is the surface gradient, and $\mathbf{G}$ is the surface identity tensor. Its tangential surface divergence equals $-(\phi/a_p)\nabla_\Omega\mu$ and therefore vanishes in the stationary states of Sec.~\ref{sec:SM-shape}, where $\mu$ is constant.

In an axisymmetric state the interface runs along the azimuthal direction, and the composition varies across it, along the meridian: $\nabla_\Omega\phi=(\phi'/h)\,\bar{\mathbf{e}}_u$, with the prime, $h$ and the unit vectors $\bar{\mathbf{e}}_u$, $\bar{\mathbf{e}}_\varphi$ as in Sec.~\ref{sec:SM-shape}. The stress components along the meridian and along the azimuth are therefore
\begin{equation}
\sigma_{uu}^{\phi}
=\bar{\mathbf{e}}_u\cdot\bm{\sigma}_{\mathrm{eq}}^{\phi}\cdot\bar{\mathbf{e}}_u
=f_\phi-\frac{\mu\phi}{a_p}-\frac{2\Lambda}{a_p}\left(\frac{\phi'}{h}\right)^2,
\qquad
\sigma_{\varphi\varphi}^{\phi}
=\bar{\mathbf{e}}_\varphi\cdot\bm{\sigma}_{\mathrm{eq}}^{\phi}\cdot\bar{\mathbf{e}}_\varphi
=f_\phi-\frac{\mu\phi}{a_p}.
\end{equation}
The line tension is the excess of the azimuthal over the meridional stress, integrated across the interface:
\begin{equation}
\gamma
=\int_0^1\left(\sigma_{\varphi\varphi}^{\phi}-\sigma_{uu}^{\phi}\right)h\,du
=\frac{2\Lambda}{a_p}\int_0^1\frac{(\phi')^2}{h}\,du
=\frac{2\Lambda}{a_p}\int\left(\partial_s\phi\right)^2ds,
\end{equation}
with $s=hu$ the meridional arclength. The isotropic part of the stress cancels, and only the diffuse interface, where $\phi'\neq0$, contributes. This is the expression quoted in the main text and plotted as $\widetilde\gamma=\gamma R_0/(k_{\mathrm B}T)$ in Fig.~1(c)--(e) there.

\section{Reduced model}
\label{sec:SM-reduced}

\subsection{Geometry, protein profile, and free energy}

\begin{figure}[h]
    \centering
    \includegraphics[width=0.95\linewidth]{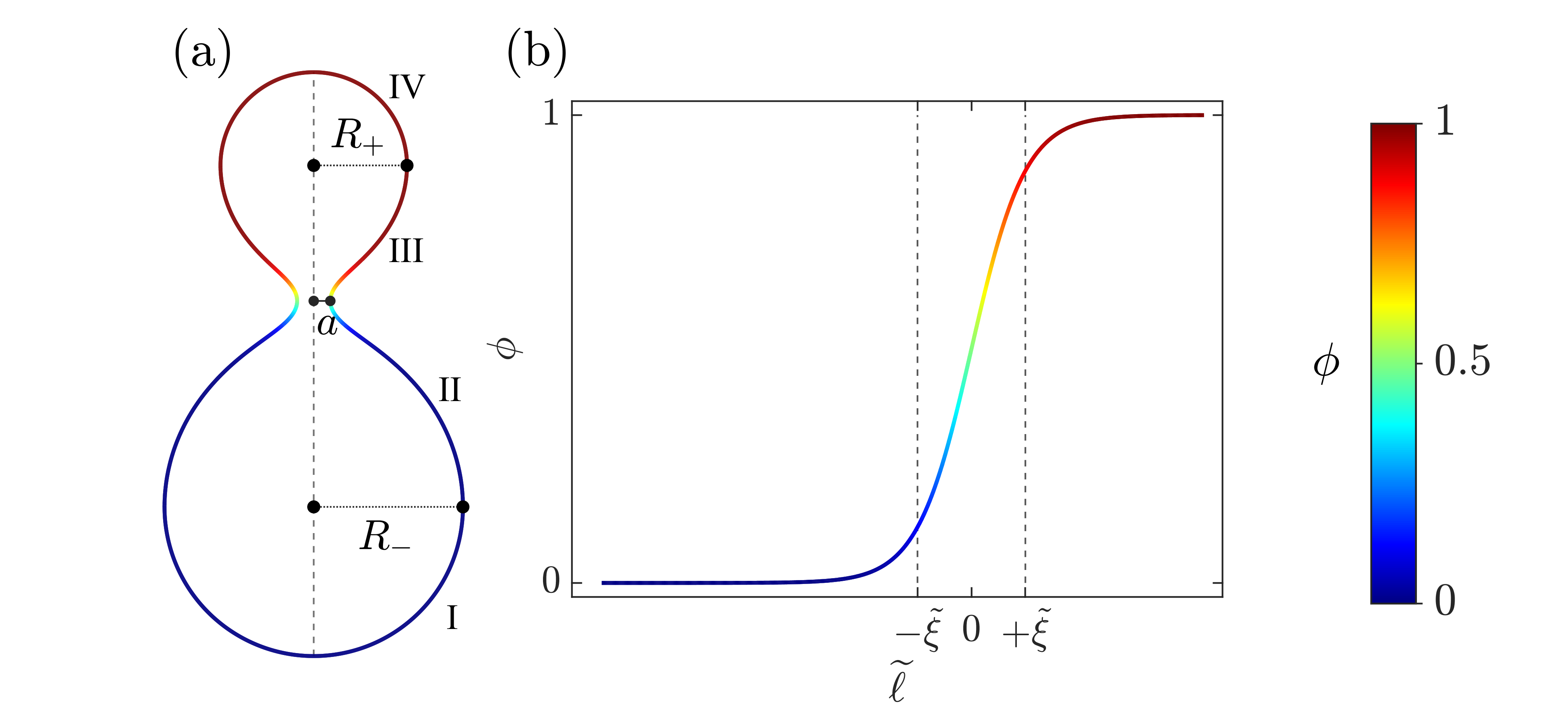}
    \caption{\textbf{Reduced-model budding geometry and prescribed protein profile.} (a) The axisymmetric membrane is divided into four regions. Regions I and IV are protein-poor and protein-rich spherical caps with radii $R_-$ and $R_+$, respectively. Regions II and III connect the caps to a neck of radius $a$. The color along the meridional contour indicates the protein fraction $\phi$. (b) Prescribed protein fraction as a function of $\widetilde\ell=\ell/R_0$, with $\ell$ the signed meridional arclength measured from the neck. The dashed lines mark $\widetilde\ell=\pm\widetilde\xi$, the half-width of the profile.}
    \label{fig:SM-reduced}
\end{figure}

The reduced model prescribes both the vesicle shape and the composition profile, each up to one free variable: the neck radius for the shape and the interface width for the profile [Fig.~\ref{fig:SM-reduced}]. It takes a single input from the full solutions, the curvature of the neck. We describe the geometry first, then the profile, the constraints and the free energy. The membrane is divided into four regions [Fig.~\ref{fig:SM-reduced}(a)]. Regions I and IV are spherical caps with radii $R_-$ and $R_+$, occupied by the protein-poor and protein-rich phases, respectively, whereas regions II and III smoothly connect these caps to a circular neck of radius $a$, which is the neck radius $r_n$ of the main text. The two connecting regions are parameterized by $\theta\in[0,\pi/2]$ as
\begin{equation}
r_\pm(\theta)=\sqrt{a^2+\left(R_\pm^2-a^2\right)\sin^2\theta},
\end{equation}
and
\begin{equation}
z_\pm(\theta)=\pm\omega_\pm\int_0^\theta
\left[r_\pm(\vartheta)+\frac{aR_\pm}{r_\pm(\vartheta)}\right]
\,\mathrm d\vartheta,
\end{equation}
where the minus and plus signs correspond to regions II and III, respectively. The dimensionless factors $\omega_-$ and $\omega_+$ control the axial extent of the two connecting regions. When $\omega_-=\omega_+=1$, the prescribed geometry reduces to the four-region toy model introduced by J\"ulicher and Lipowsky~\cite{JulicherLipowsky1996Shape}.

For a general axisymmetric surface generated by the meridional profile $(r(\theta),z(\theta))$, the magnitude of the mean curvature is
\begin{equation}
\left|H(\theta)\right|
=\left|\frac{1}{2}\left[
\frac{r_\theta z_{\theta\theta}-z_\theta r_{\theta\theta}}
{\left(r_\theta^2+z_\theta^2\right)^{3/2}}
+\frac{z_\theta}{r\sqrt{r_\theta^2+z_\theta^2}}
\right]\right|.
\end{equation}
In the reduced model, the total curvature at the neck, located at $\theta=0$, is prescribed as a function of the neck radius, with the sign convention of Sec.~\ref{sec:SM-shape}, in which a sphere has $2H>0$:
\begin{equation}
2H(0)=C(a)>0.
\label{eq:neck-curvature-condition}
\end{equation}
The curvature relation obtained from the full numerical solutions is expressed in dimensionless form as
\begin{equation}
\widetilde C(\widetilde a)=2-0.68\widetilde a,
\end{equation}
where $\widetilde a=a/R_0$ and $\widetilde C=R_0C$. The intercept matches the neck curvature of the full solutions at the fold of the open-neck branch, $2R_0H(0)=2.03$--$2.07$ for $\widetilde\Lambda=0.11$--$0.3$, and the linear term changes $\widetilde C$ by less than $4\%$ over the neck radii $\widetilde a\lesssim0.1$ at which the open-neck minimum and the barrier top are located. Along a single branch the neck curvature of the full solutions varies with $\widetilde\chi$ and $\widetilde\Lambda$, so this relation is a representative value rather than a fit to one branch. It is the only input the reduced model takes from the full solutions; everything else, including the landscapes $\widetilde F_{\mathrm{min}}(\widetilde r_n)$ and the fold boundary $L_{\rm fold}^{\rm re}$, follows from the prescribed geometry and profile alone.

Solving Eq.~\eqref{eq:neck-curvature-condition} for $\omega_\pm$ gives
\begin{equation}
\omega_\pm=\sqrt{\frac{R_\pm-a}
{\left(R_\pm+a\right)\left[1-aC(a)\right]}},
\end{equation}
which requires $aC(a)<1$, i.e., $\widetilde a<0.64$ for the relation above; the reduced model is therefore restricted to neck radii below this bound, which contains all open-neck states considered here.

The centers of the two spherical caps are located on the symmetry axis at
\begin{equation}
z_-^c=z_-\left(\frac{\pi}{2}\right),
\qquad
z_+^c=z_+\left(\frac{\pi}{2}\right).
\end{equation}
Regions I and IV are then written as
\begin{align}
r_{\mathrm I}(\theta)&=R_-\sin\theta,
&z_{\mathrm I}(\theta)&=z_-^c-R_-\cos\theta,\\
r_{\mathrm{IV}}(\theta)&=R_+\sin\theta,
&z_{\mathrm{IV}}(\theta)&=z_+^c+R_+\cos\theta.
\end{align}
Here, $\theta\in[0,\pi/2]$. These definitions ensure continuity of both position and tangent direction at the junctions between the spherical caps and the connecting regions.

To describe the protein distribution across the neck, we introduce the signed meridional arclength $\ell$, with $\ell=0$ at the neck. The arclength is taken to be negative in region II and positive in region III:
\begin{equation}
\ell_-(\theta)=-\int_0^\theta J_-(\vartheta)\,\mathrm d\vartheta,
\qquad
\ell_+(\theta)=\int_0^\theta J_+(\vartheta)\,\mathrm d\vartheta,
\end{equation}
where
\begin{equation}
J_\pm(\theta)
=\frac{\mathrm ds_\pm}{\mathrm d\theta}
=\sqrt{
\left(\frac{\mathrm dr_\pm}{\mathrm d\theta}\right)^2+
\left(\frac{\mathrm dz_\pm}{\mathrm d\theta}\right)^2}.
\end{equation}
The junctions between the connecting regions and the spherical caps, located at $\theta=\pi/2$, correspond to
\begin{equation}
\ell_-^b=\ell_-\left(\frac{\pi}{2}\right)<0,
\qquad
\ell_+^b=\ell_+\left(\frac{\pi}{2}\right)>0.
\end{equation}

The protein distribution in regions II and III is prescribed by the smooth profile shown in Fig.~\ref{fig:SM-reduced}(b):
\begin{equation}
\phi(\ell)=
\frac{\tanh(\ell/\xi)-\tanh(\ell_-^b/\xi)}
{\tanh(\ell_+^b/\xi)-\tanh(\ell_-^b/\xi)},
\qquad
\ell_-^b\leq\ell\leq\ell_+^b.
\end{equation}
This form ensures that $\phi(\ell_-^b)=0$ and $\phi(\ell_+^b)=1$, matching the uniform values $\phi=0$ in region I and $\phi=1$ in region IV. The interface is centered at the neck. The interface length is therefore $2\pi a$, and the interface width is close to $2\xi$, as shown next.

The two width measures used in this work are related by this factor of two. The width quoted in the main text and in Fig.~1(c)--(e) is
\begin{equation}
w=\frac{\phi_{\max}-\phi_{\min}}{\max_s\left|\partial_s\phi\right|},
\end{equation}
with $\phi_{\min}=0$ and $\phi_{\max}=1$ here. The profile above has its maximal slope at the neck, so $w=\xi[\tanh(\ell_+^b/\xi)-\tanh(\ell_-^b/\xi)]$. For an untruncated $\tanh$ profile the bracket equals $2$; for the profiles used here it differs from $2$ by less than $1\%$, so $w=2\xi$.

For each prescribed pair $(a,\xi)$, the spherical-cap radii $R_-$ and $R_+$ are determined by conservation of the total membrane area $A=4\pi R_0^2$ and the total protein content. The membrane area of the prescribed geometry is
\begin{align}
A(a,\xi)=2\pi\Bigg[&R_-^2+R_+^2
+\int_0^{\pi/2}r_-(\theta)J_-(\theta)\,\mathrm d\theta\notag\\
&+\int_0^{\pi/2}r_+(\theta)J_+(\theta)\,\mathrm d\theta\Bigg],
\end{align}
and area conservation requires
\begin{equation}
A(a,\xi)=A.
\end{equation}
Because $\phi$ is the local protein area fraction, the total membrane area occupied by proteins is
\begin{align}
A_\phi
\equiv\int_\Omega\phi\,\mathrm dA
=2\pi\Bigg[&R_+^2
+\int_0^{\pi/2}r_-(\theta)\phi_-(\theta)J_-(\theta)\,\mathrm d\theta\notag\\
&+\int_0^{\pi/2}r_+(\theta)\phi_+(\theta)J_+(\theta)\,\mathrm d\theta\Bigg],
\end{align}
where
\begin{equation}
\phi_\pm(\theta)=\phi[\ell_\pm(\theta)].
\end{equation}
Since each unit occupies an area $a_p$, the total protein number is $N=A_\phi/a_p$. Protein conservation therefore requires
\begin{equation}
A_\phi=\phi_0A,
\end{equation}
where $\phi_0$ is the prescribed mean protein fraction. No volume constraint is imposed in this reduced-model construction. Thus, for prescribed $a$, $\xi$, and $C(a)$, the two conservation conditions determine $R_-$ and $R_+$.

The total free energy is decomposed into the contributions from the four regions shown in Fig.~\ref{fig:SM-reduced}(a):
\begin{equation}
F(a,\xi)
=F_{\mathrm I}+F_{\mathrm{II}}+F_{\mathrm{III}}+F_{\mathrm{IV}}.
\end{equation}
Regions I and IV are spherical caps with uniform protein fractions $\phi=0$ and $\phi=1$, respectively. The protein free-energy contributions vanish in both regions, leaving only the Helfrich bending energy. Each hemispherical cap therefore contributes
\begin{equation}
F_{\mathrm I}=F_{\mathrm{IV}}
=2\pi R_\pm^2\int_0^{\pi/2}
\frac{\kappa}{2}\left(\frac{2}{R_\pm}\right)^2
\sin\theta\,\mathrm d\theta
=4\pi\kappa.
\end{equation}
The free energies of the two connecting regions are
\begin{equation}
F_{\mathrm{II}}
=2\pi\int_0^{\pi/2}
r_-(\theta)J_-(\theta)f_-(\theta)\,\mathrm d\theta,
\end{equation}
and
\begin{equation}
F_{\mathrm{III}}
=2\pi\int_0^{\pi/2}
r_+(\theta)J_+(\theta)f_+(\theta)\,\mathrm d\theta,
\end{equation}
where
\begin{align}
f_\pm(\theta)
={}&\frac{\kappa}{2}\left[2H_\pm(\theta)\right]^2
+\frac{1}{a_p}\Bigg\{
\Lambda\left[
\frac{1}{J_\pm(\theta)}
\frac{\mathrm d\phi_\pm}{\mathrm d\theta}
\right]^2
+\chi\phi_\pm(1-\phi_\pm)\notag\\
&+k_{\mathrm B}T\left[
\phi_\pm\ln\phi_\pm
+(1-\phi_\pm)\ln(1-\phi_\pm)
\right]\Bigg\}.
\end{align}
Here, $H_\pm(\theta)$ are the mean curvatures of regions II and III, and
\begin{equation}
\frac{\mathrm d\phi_\pm}{\mathrm ds}
=\frac{1}{J_\pm(\theta)}
\frac{\mathrm d\phi_\pm}{\mathrm d\theta}.
\end{equation}
The total free energy is therefore
\begin{equation}
F(a,\xi)=8\pi\kappa+F_{\mathrm{II}}+F_{\mathrm{III}}.
\end{equation}
Thus, for each prescribed pair $(a,\xi)$, the relations above uniquely determine the total free energy $F(a,\xi)$. Minimizing $F(a,\xi)$ over $\xi$ at each $a$ gives the optimal width $\xi^*(a)$ and the constrained landscape $F_{\mathrm{min}}(a)=F(a,\xi^*(a))$ of the main text.

The forces in Fig.~2(c),(d) of the main text follow from the same model. With $\widetilde{r}_n=a/R_0$, the bending resistance $\Pi_b$ and the interfacial pull $\Pi_p$ defined in the main text are obtained by differentiating the bending and protein parts of $F(a,\xi^*)$ along the optimal width $\xi^*(a)$. Their difference reproduces $dF_{\mathrm{min}}/dr_n$, so their intersections are the extrema of $\widetilde{F}_{\mathrm{min}}(\widetilde{r}_n)$. Because $\Pi_b$ derives from the prescribed geometry and the prescribed neck curvature, it is nearly the same curve for all $(\widetilde\Lambda,\widetilde\chi)$ [black curves in Fig.~2(c) of the main text and in Fig.~\ref{fig:SM-smalllambda}]. For $\widetilde r_n\lesssim0.1$ the curves differ by less than $2\times10^{-4}$ across $\widetilde\chi$ at fixed $\widetilde\Lambda$ and by less than $5\times10^{-4}$ across all 27 landscapes with $\widetilde\Lambda=0.02$--$0.45$; at $\widetilde r_n=0.3$ they differ by less than $1\%$. The dependence on $\widetilde\Lambda$ enters through the radii $R_\pm$ and grows with the interface width: at $\widetilde\Lambda=0.8$ and $1.2$ the curve departs from that at $\widetilde\Lambda=0.15$ by $1.2\%$ and $3\%$ at $\widetilde r_n=0.2$. In this range $\Pi_b$ is fixed by the geometry to good accuracy.

The non-monotonic pull of Fig.~2(c) of the main text results from two effects of neck narrowing that act in opposite directions (Table~\ref{tab:SM-pull}, $\widetilde\Lambda=0.15$, $\widetilde\chi=21$). The first is geometric: narrowing the neck shortens the interface only where it lies close to the neck. We measure this by $\langle\partial r/\partial a\rangle$, the mean of $\partial r/\partial a=a\cos^2\theta/r$ at fixed $\theta$ over regions II and III, weighted by $(\partial_s\phi)^2$. While the interface is narrower than the neck, $\langle\partial r/\partial a\rangle\approx1$ and the pull is close to $2\pi\gamma$, with $\gamma$ the line tension of the profile at $\xi^*$, computed as in Sec.~\ref{sec:SM-linetension}. The gradient and bulk parts of the interfacial energy are then nearly equal, $116$ and $112\,k_{\mathrm B}T$ at $\widetilde r_n=0.27$, as for a planar interface. The interface becomes wider than the neck at $\widetilde r_n\approx0.13$. An increasing part of it then lies on the flaring shoulders, whose radius changes little as the neck narrows, and $\langle\partial r/\partial a\rangle$ falls to $0.83$ at the minimum of the pull and to $0.14$ at $\widetilde r_n=10^{-4}$. The second effect is compression. The optimal width shrinks as the neck narrows, from $\widetilde\xi^*=0.073$ to $0.0039$, although far more slowly than the neck, so $\widetilde w/\widetilde r_n$ grows from $0.54$ to $79$. The composition gradients steepen, and $\widetilde\gamma$ rises from $136$ to $2543$. Down to $\widetilde r_n\approx0.03$ the geometric effect dominates, and $\Pi_p$ falls from $822$ to a minimum of $746\,k_{\mathrm B}T/R_0$. Below it the rise of $\gamma$ dominates, and $\Pi_p$ reaches $1130$ at $\widetilde r_n=10^{-4}$. Both parts of the interfacial energy contribute to this rise. Between the minimum and $\widetilde r_n=10^{-4}$ the gradient part adds $228$ and the bulk part $155\,k_{\mathrm B}T/R_0$ to $\Pi_p$.

\begin{table}[tb]
\begin{ruledtabular}
\begin{tabular}{ccccccc}
$\widetilde r_n$ & $\widetilde\xi^*$ & $\widetilde w/\widetilde r_n$ & $\widetilde\gamma$ & $\langle\partial r/\partial a\rangle$ & $\Pi_p$ & $\Pi_p/2\pi\gamma$ \\
\hline
$0.27$      & $0.073$  & $0.54$ & $136$  & $0.99$ & $822$  & $0.96$ \\
$0.10$      & $0.065$  & $1.3$  & $155$  & $0.95$ & $782$  & $0.81$ \\
$0.03$      & $0.046$  & $3.1$  & $218$  & $0.83$ & $746$  & $0.55$ \\
$0.013$     & $0.034$  & $5.2$  & $298$  & $0.71$ & $762$  & $0.41$ \\
$10^{-3}$   & $0.011$  & $23$   & $888$  & $0.34$ & $941$  & $0.17$ \\
$10^{-4}$   & $0.0039$ & $79$   & $2543$ & $0.14$ & $1130$ & $0.07$ \\
\end{tabular}
\end{ruledtabular}
\caption{\textbf{Origin of the non-monotonic pull.} Reduced model at $\widetilde\Lambda=0.15$ and $\widetilde\chi=21$: optimal half-width $\widetilde\xi^*$, ratio of interface width $\widetilde w=2\widetilde\xi^*$ to neck radius, line tension $\widetilde\gamma=\gamma R_0/k_{\mathrm B}T$ of the profile, interface-weighted mean $\langle\partial r/\partial a\rangle$, and pull $\Pi_p$ in units of $k_{\mathrm B}T/R_0$. The minimum of $\Pi_p$, $746\,k_{\mathrm B}T/R_0$, lies at $\widetilde r_n\approx0.029$.}
\label{tab:SM-pull}
\end{table}

\subsection{Sensitivity to the neck-curvature relation}

Replacing $\widetilde C(\widetilde a)=2-m\widetilde a$ by other values of $m$ at $\widetilde\Lambda=0.15$ changes the barrier height only weakly and leaves the fold essentially where it is (Table~\ref{tab:SM-slope}). Over the range $m=0$--$1.4$, from zero to about twice the value $m=0.68$ used throughout, the barrier at $\widetilde\chi=15$ varies by $4\%$ and the barrier at $\widetilde\chi=18$ by $2\%$, while the fold stays at $\widetilde\chi_c=21.03$ throughout. The intercept matters more for the barrier than for the fold: replacing $2$ by values from $1$ to $3.3$, the range of $2R_0H(0)$ at the smallest necks of the full solutions for $\widetilde\Lambda=0.075$--$2$, changes the barrier at $\widetilde\chi=15$ from $7.9$ to $3.2\,k_{\mathrm B}T$ and shifts $\widetilde\chi_c$ from $21.1$ to $20.7$. The fold therefore does not depend on the details of the prescribed neck curvature.

\begin{table}[tb]
\begin{ruledtabular}
\begin{tabular}{lccccc}
$m$ & $0$ & $0.34$ & $0.68$ & $1.0$ & $1.4$ \\
\hline
$\Delta\widetilde F$ at $\widetilde\chi=15$ & $5.36$ & $5.41$ & $5.47$ & $5.52$ & $5.59$ \\
$\Delta\widetilde F$ at $\widetilde\chi=18$ & $1.47$ & $1.48$ & $1.48$ & $1.49$ & $1.49$ \\
$\widetilde\chi_c$ & $21.03$ & $21.03$ & $21.03$ & $21.03$ & $21.03$ \\
\end{tabular}
\end{ruledtabular}
\caption{\textbf{Sensitivity to the neck-curvature slope.} Reduced model at $\widetilde\Lambda=0.15$ with $\widetilde C(\widetilde a)=2-m\widetilde a$; here $\Delta\widetilde F$ is the barrier height in units of $k_{\mathrm B}T$ and $\widetilde\chi_c$ the fold. The value used throughout is $m=0.68$.}
\label{tab:SM-slope}
\end{table}

\subsection{Residual interfacial energy at the closed neck}
\label{sec:SM-residue}

As $a\to0$ the bending part of $F(a,\xi^*)$ approaches $16\pi\kappa$, the value of two spheres. The interfacial part, however, does not vanish. The prescribed $\tanh$ profile retains a finite gradient across a neck of vanishing radius, and the corresponding energy tends to
\begin{equation}
\lim_{a\to0}\left(F_{\mathrm{II}}+F_{\mathrm{III}}\right)_{\mathrm{grad}}
\simeq93\,\widetilde\Lambda\,k_{\mathrm B}T,
\end{equation}
with the coefficient lying between $93.0$ and $93.3$ across all ten $(\widetilde\Lambda,\widetilde\chi)$ landscapes examined and independent of $\widetilde\chi$. The closed-neck limit of the reduced model is therefore not $16\pi\kappa$, the large-$\chi$ limit of the complete-budding reference energy of Sec.~\ref{sec:SM-CB}, but exceeds it by this residue. A residue of comparable size appears in the full model, where it decreases only logarithmically as the neck closes. On the two closing trajectories of Sec.~\ref{sec:SM-dynamics}, at $\widetilde\Lambda=0.4$, the gradient energy falls from $37\,k_{\mathrm B}T$ at $\widetilde r_n=0.016$, close to $93\widetilde\Lambda\,k_{\mathrm B}T=37\,k_{\mathrm B}T$, to $24\,k_{\mathrm B}T$ at $\widetilde r_n=0.003$, the smallest neck radius reached. For $\widetilde r_n<0.03$ it follows $c_1/\ln(c_2/\widetilde r_n)$ to within $0.3\,k_{\mathrm B}T$, with $c_2\approx0.4$ and $c_1\approx119$. This is close to $\pi\widetilde\Lambda R_0^2/a_p=126$, the value for a harmonic composition step between two spheres joined by a neck of radius $r_n$, whose square-gradient energy, being invariant under conformal maps, depends on $r_n$ only through $\ln(R_0/r_n)$. Extrapolated with this form, it would fall below $10\,k_{\mathrm B}T$ only at $\widetilde r_n\approx3\times10^{-6}$, so the complete-budding reference energy, which contains no interface, is not attained before the neck is severed. For the reduced model this has two consequences. The closed-neck end of the landscape cannot be identified with the complete-budding reference, so the reduced model cannot be used to locate $L_{\rm CB}$. The barrier and the fold, on the other hand, are defined by the extrema of $\widetilde F_{\mathrm{min}}$ at fixed $\widetilde\Lambda$ and $\widetilde\chi$ and do not refer to that reference.

\section{Onset of the deformed branch}
\label{sec:SM-dcocan}

\begin{figure}[h]
    \centering
    \includegraphics[width=0.6\linewidth]{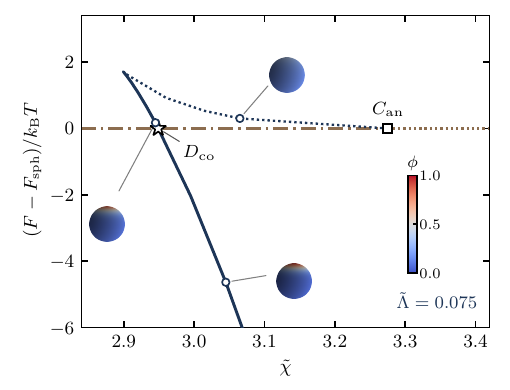}
    \caption{\textbf{Onset of the deformed branch.} Enlargement of the left inset of Fig.~1(a) of the main text, at $\widetilde{\Lambda}=0.075$ and $\phi_0=0.2$. Energies are measured from the uniform sphere. Blue, phase-separated deformed branch; brown dash-dotted, uniform sphere. Solid (dotted) curves: stable (unstable) solutions. Symbols: $D_{\rm co}$ (\ding{73}), $C_{\rm an}$ ($\square$). Shapes are shown at the open circles, colored by the protein fraction $\phi$.}
    \label{fig:SM-dcocan}
\end{figure}

The low-$\widetilde{\chi}$ region of Fig.~1(a) of the main text, where the lowest-energy state switches from the uniform sphere to the deformed branch, is enlarged in Fig.~\ref{fig:SM-dcocan}. The deformed branch (blue in Fig.~\ref{fig:SM-dcocan}) leaves the uniform sphere at $C_{\rm an}$, $\widetilde\chi_{\rm an}=3.275$. It first extends toward smaller $\widetilde{\chi}$, as an unstable solution (dotted) in which a protein-rich domain begins to form (upper shape in Fig.~\ref{fig:SM-dcocan}). At a turning point, $\widetilde\chi\approx2.90$, it bends back toward larger $\widetilde{\chi}$ and becomes stable (solid), and phase separation then grows progressively more pronounced (lower two shapes in Fig.~\ref{fig:SM-dcocan}).

The stable part of the deformed branch crosses the energy of the uniform sphere at $D_{\rm co}$ (\ding{73} in Fig.~\ref{fig:SM-dcocan}), i.e., at the value $\widetilde\chi_{\rm co}\approx2.95$ at which the two energies are equal. For $\widetilde{\chi}<\widetilde{\chi}_{\rm co}$ the uniform sphere has the lower energy, and for $\widetilde{\chi}>\widetilde{\chi}_{\rm co}$ the deformed state does. The lowest-energy state therefore switches discontinuously at $D_{\rm co}$. The uniform sphere nevertheless remains locally stable beyond $D_{\rm co}$ and loses linear stability only at $C_{\rm an}$ (Sec.~\ref{sec:SM-sphere}). In the interval $\widetilde{\chi}_{\rm co}<\widetilde{\chi}<\widetilde{\chi}_{\rm an}$ the deformed state is thus the lowest in energy among the computed states, while the uniform sphere is metastable.

\section{Interface width and neck radius along the deformed branches}
\label{sec:SM-widthneck}

\begin{figure}[h]
    \centering
    \includegraphics[width=\linewidth]{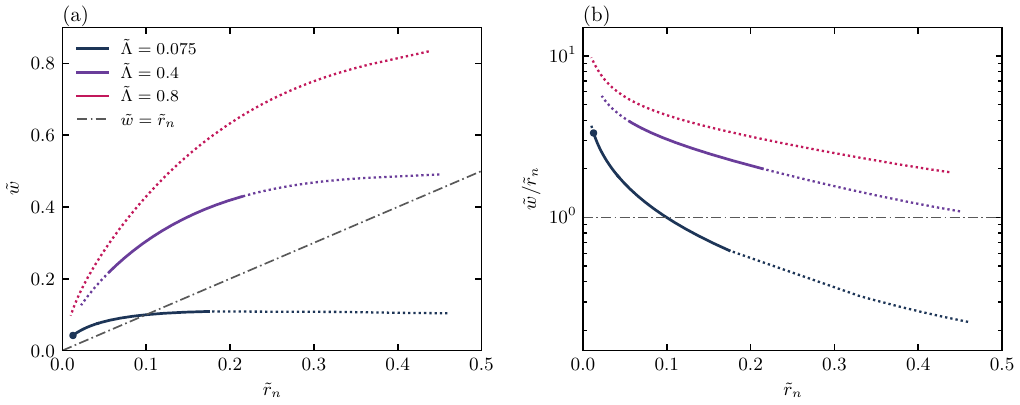}
    \caption{\textbf{Interface width and neck radius.} (a) Interface width $\widetilde w$ and (b) its ratio to the neck radius, $\widetilde w/\widetilde r_n$, against $\widetilde r_n$ along the branches of Fig.~1(c)--(e) of the main text, for $\widetilde\Lambda=0.075$, $0.4$, and $0.8$; $\widetilde\chi$ varies along the curves. Solid (dotted) curves: stable (unstable) solutions; filled dot, the fold at $\widetilde\Lambda=0.075$; gray dash-dotted line, $\widetilde w=\widetilde r_n$.}
    \label{fig:SM-widthneck}
\end{figure}

The interface width and neck radius of Fig.~1(c)--(e) of the main text are plotted against each other in Fig.~\ref{fig:SM-widthneck}(a), and their ratio in Fig.~\ref{fig:SM-widthneck}(b). Along every branch the interface width decreases as the neck constricts, but more slowly than the neck radius, so that $\widetilde w/\widetilde r_n$ grows as $\widetilde r_n\to0$ [Fig.~\ref{fig:SM-widthneck}(b)]. Only the $\widetilde\Lambda=0.075$ curve crosses the line $\widetilde w=\widetilde r_n$, at $\widetilde r_n\approx0.10$ [Fig.~\ref{fig:SM-widthneck}(a),(b)], close to $D_{\rm bud}$; the other two lie entirely above it. The solid portions give the range of stable open-neck states in terms of the neck radius [Fig.~\ref{fig:SM-widthneck}(a),(b)]. At $\widetilde\Lambda=0.075$ this range extends from $\widetilde r_n\approx0.17$ down to $\widetilde r_n\approx0.013$, where it ends at the fold, $\widetilde\chi_c=43.5$ (filled dot), with $\widetilde w/\widetilde r_n\approx3.3$ [Fig.~\ref{fig:SM-widthneck}(b)]. At $\widetilde\Lambda=0.4$ the range is bounded at both ends, $0.06\lesssim\widetilde r_n\lesssim0.23$, and at $\widetilde\Lambda=0.8$ no stable segment exists. The window of stable open-neck states therefore contracts with increasing $\widetilde\Lambda$ and finally closes.

Where budding sets in, at $D_{\rm bud}$ for $\widetilde\Lambda=0.075$ and $0.4$ and at the fold that ends the pear branch for $\widetilde\Lambda=0.8$, the pear-shaped solutions of Fig.~1(c)--(e) of the main text have $\widetilde w=0.108$, $0.52$ and $0.88$ and $\widetilde\gamma=108$, $117$ and $135$, i.e., $w=11$, $52$ and $88\,$nm and $\gamma=4.5$, $4.8$ and $5.6\,$pN for $R_0=100\,$nm and $k_{\mathrm B}T=4.114\,$pN\,nm.

\section{Endpoint of the fold boundary}
\label{sec:SM-foldend}

\begin{figure}[h]
    \centering
    \includegraphics[width=0.9\linewidth]{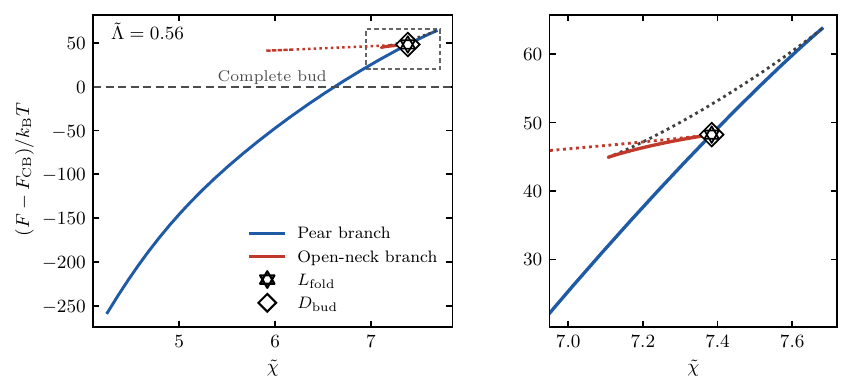}
    \caption{\textbf{Endpoint of $\boldsymbol{L_{\rm fold}}$.} Stationary-branch energies at $\widetilde{\Lambda}=0.56$, used to define where $L_{\rm fold}$ ends. Left: energy relative to complete budding, $(F-F_{\rm CB})/k_{\rm B}T$, versus $\widetilde\chi$; right: enlargement of the dashed box. Blue, pear branch; red, open-neck branch; black dotted, unstable part of the Gibbs loop that joins them; $L_{\rm fold}$ (\ding{65}), fold of the open-neck branch, which coincides here with $D_{\rm bud}$ ({\large$\diamond$}), where the open-neck and pear branches are equal in energy. Solid (dotted) curves: stable (unstable) solutions.}
    \label{fig:SM-foldend}
\end{figure}

In Fig.~3 of the main text $L_{\rm fold}$ is drawn only up to $\widetilde\Lambda\approx0.56$. The reason can be read off the energies of the two stable solution types at this value, the pear branch (blue) and the open-neck branch (red), shown in Fig.~\ref{fig:SM-foldend}. For smaller $\widetilde{\Lambda}$ the stable open-neck part crosses the pear branch, as in the Gibbs loop of Fig.~1(a) of the main text, and beyond the crossing it is the lower of the two in energy, up to its fold. With increasing $\widetilde\Lambda$ the crossing moves toward the fold. At $\widetilde\Lambda=0.56$ it has reached it: the stable open-neck part (red, solid) lies above the pear branch everywhere and touches it only at the fold (\ding{65}, {\large$\diamond$}) (right panel of Fig.~\ref{fig:SM-foldend}). For larger $\widetilde\Lambda$ the open-neck part is never the lower of the two, and we therefore end $L_{\rm fold}$ at $\widetilde\Lambda\approx0.56$. The end of $L_{\rm fold}$ differs from the disappearance of the stable open-neck state, which is read off the stationary branches directly: a stable open-neck segment still exists at $\widetilde\Lambda=0.56$ (Fig.~\ref{fig:SM-foldend}) and none exists at $\widetilde\Lambda=0.8$ (Sec.~\ref{sec:SM-widthneck}), so the critical value $\widetilde\Lambda^*$ at which the segment closes satisfies $0.56<\widetilde\Lambda^*\le0.8$. How it closes can also be read off the branches. Along a single deformed branch there are three folds [Fig.~1(d) of the main text, $\widetilde\Lambda=0.4$]: the upper fold of the Gibbs loop, at which the stable pear part ends ($\widetilde\chi\approx8.95$); its lower fold, at which the stable open-neck part begins ($\widetilde\chi\approx8.35$); and $L_{\rm fold}$, at which the stable open-neck part ends ($\widetilde\chi\approx9.25$). The stable open-neck segment is the interval between the last two. It shortens with increasing $\widetilde\Lambda$, from about $0.9$ in $\widetilde\chi$ at $\widetilde\Lambda=0.4$ to $0.27$ at $\widetilde\Lambda=0.56$ (right panel of Fig.~\ref{fig:SM-foldend}, $\widetilde\chi\approx7.11$--$7.38$), and at $\widetilde\Lambda^*$ the two folds meet and annihilate in a cusp. At $\widetilde\Lambda=0.8$ only the first fold is left, at $\widetilde\chi\approx6.9$, and the branch beyond it is unstable throughout; the merged pair has left a near-vertical inflection at $\widetilde\chi\approx6.15$ in all three curves of Fig.~1(e) of the main text, which indicates that $\widetilde\Lambda^*$ lies not far below $0.8$.

\section{Dynamic test of stability and neck closure}
\label{sec:SM-dynamics}

The stability assignment of Sec.~\ref{sec:SM-numerics} and the closure of the neck beyond the fold are checked here by time integration of a dissipative dynamics for the shape and composition. The dynamics follows from Onsager's variational principle, with the free energy of Eq.~\eqref{eq:SM-F} and the dissipation
\begin{equation}
\mathcal{D}=\int\left[2\eta_s\,\mathbf S:\mathbf S+\Gamma\,|\mathbf v_\parallel|^2+\frac{k_{\mathrm B}T}{D\,a_p\,\phi}\,|\mathbf j|^2\right]dA,
\label{eq:SM-dissipation}
\end{equation}
where $\mathbf S$ is the in-plane rate of deformation, traceless because membrane area is conserved locally, $\eta_s$ the membrane shear viscosity, $\mathbf v_\parallel$ the tangential velocity, $\Gamma$ a tangential friction coefficient, $\mathbf j$ the protein flux, and $D$ the protein diffusivity. Membrane area is conserved locally, protein number through the flux $\mathbf j$, and the pressure difference is zero, as in the stationary problem; the shapes remain axisymmetric. Time is measured in units of $\tau_D=R_0^2/D$, with $\eta_sD/\kappa=7.8\times10^{-3}$ and $\Gamma R_0^2/\eta_s=0.01$.

The free energy decreases monotonically, $dF/dt=-\mathcal D\le0$, and the fixed points of the dynamics are the stationary states of Sec.~\ref{sec:SM-shape}. Linearized about a stationary state, the dynamics takes the form $\mathsf M\dot{\mathbf x}=-\mathsf H\mathbf x$, with $\mathsf M$ the positive-definite dissipation matrix of Eq.~\eqref{eq:SM-dissipation} and $\mathsf H$ the constrained second variation of $F$. A stationary state is therefore dynamically stable if and only if $\mathsf H$ is positive definite apart from the rigid translation along the symmetry axis, whatever the values of $\eta_s$, $\Gamma$, and $D$. A state that departs after a perturbation is therefore not a local minimum of $F$; one that returns is consistent with a minimum along the perturbed direction.

\begin{figure}[h]
\centering
\includegraphics[width=0.85\linewidth]{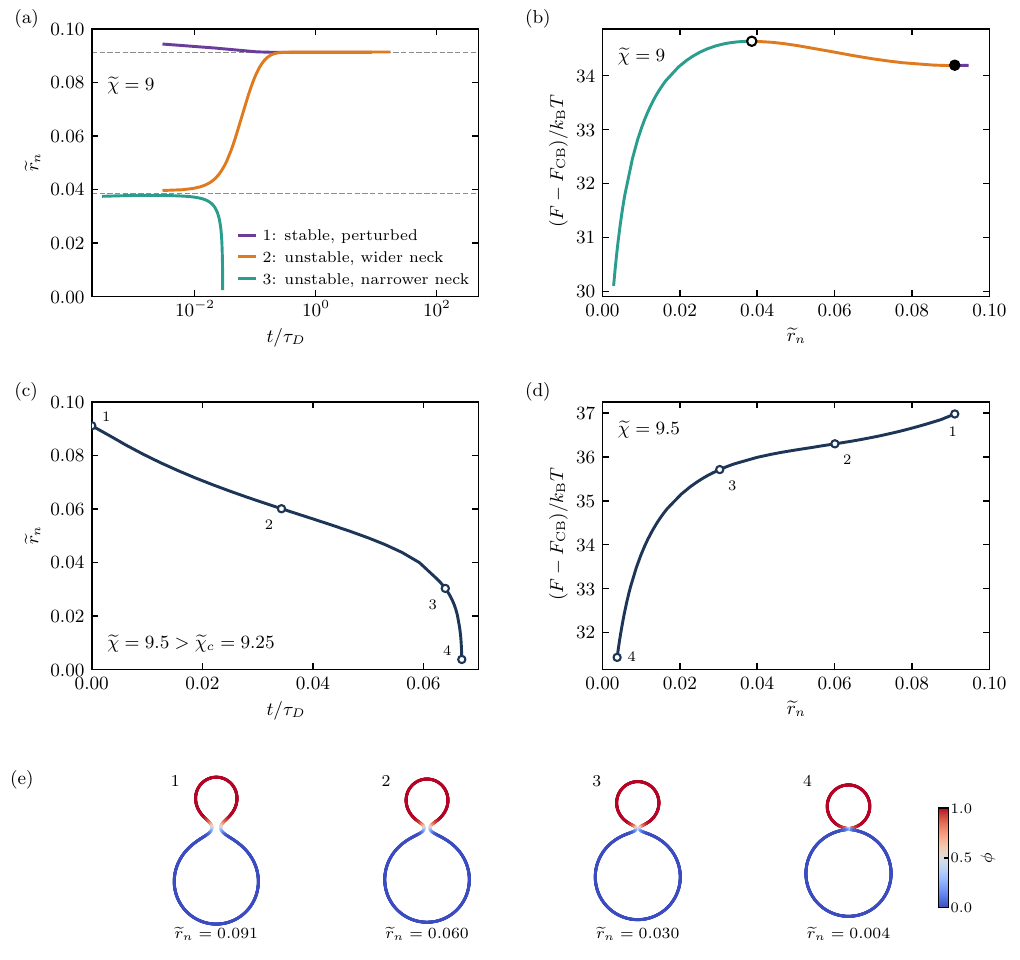}
\caption{\textbf{Dynamic test of stability and neck closure at $\boldsymbol{\widetilde\Lambda=0.4}$.} (a) Neck radius versus time and (b) free energy versus neck radius at $\widetilde\chi=9$, starting from the stable open-neck state (1) and from the unstable one toward a wider (2) and a narrower (3) neck; dashed lines in (a) and circles in (b), the stable (filled) and unstable (open) stationary states. (c) Neck radius versus time and (d) free energy versus neck radius at $\widetilde\chi=9.5$, above the fold, starting from the stable open-neck state at $\widetilde\chi=9$; circles mark the shapes in (e), meridians colored by $\phi$.}
\label{fig:SM-dynamics}
\end{figure}

We take $\widetilde\Lambda=0.4$, the branch of Fig.~1(b),(d) of the main text, whose open-neck fold lies at $\widetilde\chi_c=9.25$. At $\widetilde\chi=9$ this branch has a stable open-neck state ($\widetilde r_n=0.091$) and, at a smaller neck radius, an unstable one ($\widetilde r_n=0.039$), $0.44\,k_{\mathrm B}T$ higher in energy [filled and open circles in Fig.~\ref{fig:SM-dynamics}(b)]. The stable state, with its neck widened by $5\%$ and protein redistributed near the neck at fixed protein number, which adds $0.2\,k_{\mathrm B}T$, returns to itself (trajectory 1 in Fig.~\ref{fig:SM-dynamics}(a),(b)). The unstable state, with its neck widened by $5\%$, relaxes to the stable state within $0.2\,\tau_D$ (trajectory 2); with its neck narrowed by $5\%$, it constricts to $\widetilde r_n<0.003$ within $0.03\,\tau_D$, where the integration is stopped (trajectory 3) [Fig.~\ref{fig:SM-dynamics}(a)]. Along both paths the free energy decreases monotonically from that of the unstable state [Fig.~\ref{fig:SM-dynamics}(b)]. The unstable state is therefore the saddle between the open-neck state and neck closure, and its energy above the stable state is the barrier $\Delta\widetilde F_{\rm full}$ defined in Fig.~2(b) of the main text. Trajectories 1 and 2 end within $0.005\,k_{\mathrm B}T$ and $0.1\%$ in $\widetilde r_n$ of each other.

Above the fold, at $\widetilde\chi=9.5$, the branch has no open-neck state. Started from the stable open-neck state at $\widetilde\chi=9$, the neck radius decreases monotonically [Fig.~\ref{fig:SM-dynamics}(c)]; its rate first falls from $1.2$ to $0.7\,\tau_D^{-1}$, down to $\widetilde r_n\approx0.06$, and then rises by two orders of magnitude, to $100\,\tau_D^{-1}$ at $\widetilde r_n=0.004$, and the free energy decreases with it [Fig.~\ref{fig:SM-dynamics}(d)], through the shapes of Fig.~\ref{fig:SM-dynamics}(e). The integration is stopped at $\widetilde r_n=0.004$, where the interface width is ten times the neck radius and $F-F_{\rm CB}=31\,k_{\mathrm B}T$; this remaining energy is discussed in Sec.~\ref{sec:SM-residue}.

Each time step is implicit: the shape and composition at $t+\Delta t$ solve a boundary-value problem in which the rates are the differences from the configuration at $t$ divided by $\Delta t$, solved with \texttt{bvp5c} as in Sec.~\ref{sec:SM-numerics}, on an adaptive mesh of at most $5000$ points. The time step is $\Delta t=3.1\times10^{-3}\,\tau_D$, or $3.1\times10^{-4}\,\tau_D$ for trajectory 3. On trajectories 1 and 2 it is increased tenfold once the state is close to the stable one; on trajectory 3 and the trajectory at $\widetilde\chi=9.5$ it is reduced tenfold two and three times, respectively, as the closure accelerates. Each continuation starts from the last computed configuration. Across each reduction the closing rate $d\widetilde r_n/dt$ changes by $3$--$6\%$, comparable to its change over the following step, so the rate shows no jump where the step is reduced. The free energy, recomputed from the solutions, decreases monotonically to within $0.002\,k_{\mathrm B}T$.

\section{Comparison with sharp-interface theory}
\label{sec:SM-sharp}

\subsection{Pinch-off limit of the bending resistance}
\label{sec:SM-pinch}

Although the reduced model contains no sharp-interface input, it reproduces the classical neck condition in the pinch-off limit. As $\widetilde r_n\to0$ the bending resistance saturates at
\begin{equation}
\Pi_b\left(\widetilde r_n\to0\right)=841.5\,\frac{k_{\mathrm B}T}{R_0},
\end{equation}
the same value for all ten $(\widetilde\Lambda,\widetilde\chi)$ landscapes examined, since $\Pi_b$ follows from the prescribed neck curvature alone. Read as the line-tension force $2\pi\gamma$ that an interface encircling a neck of radius $\widetilde r_n\to0$ would have to supply to balance it, this corresponds to
\begin{equation}
\frac{\Pi_b}{2\pi}=133.9\,\frac{k_{\mathrm B}T}{R_0}.
\end{equation}

The classical ideal-neck condition for a limit shape made of two spheres with equal bending rigidity and zero spontaneous curvature [Eq.~(15) of Ref.~\cite{JulicherLipowsky1996Shape}, proved for non-axisymmetric limit shapes as well in Ref.~\cite{YangP2017General}] reads
\begin{equation}
\gamma_{\mathrm{ideal}}=2\kappa\left(\frac{1}{R_1}+\frac{1}{R_2}\right),
\qquad
R_1=\sqrt{1-\phi_0}\,R_0,
\qquad
R_2=\sqrt{\phi_0}\,R_0,
\label{eq:SM-ideal-neck}
\end{equation}
where the radii follow from the area partition of the limit shape at mean protein fraction $\phi_0$ (Sec.~\ref{sec:SM-CB}). At $\phi_0=0.2$ and $\kappa=20k_{\mathrm B}T$ this gives
\begin{equation}
\gamma_{\mathrm{ideal}}=134.16\,\frac{k_{\mathrm B}T}{R_0},
\qquad
\frac{\gamma_{\mathrm{ideal}}R_0}{\kappa}=6.708 .
\end{equation}
The reduced-model value $133.9\,k_{\mathrm B}T/R_0$ agrees with it to $0.2\%$. The bending side of the reduced model thus agrees with the sharp-interface limit, and the departures reported in the main text come from the interfacial pull $\Pi_p$.

\subsection{Open-neck fold of the full model}

Table~\ref{tab:SM-foldvesicle} lists, along $L_{\rm fold}$ of Fig.~3 of the main text, the neck radius $\widetilde r_n$ and interface width $\widetilde w$ of the fold solution and the line tension $\widetilde\gamma$ computed from it by the formula of Sec.~\ref{sec:SM-linetension}. Tightening the relative tolerance to $10^{-4}$ leaves $\widetilde\chi_c$ unchanged to four decimals, and lowering the entropy cutoff to $10^{-5}$ shifts it by at most $0.3\%$. The last column gives the fold $\widetilde\chi_c^{\rm re}$ of the reduced model, which lies within $10\%$ of the full-model value, below it for $\widetilde\Lambda\le0.2$ and above it for larger $\widetilde\Lambda$.

\begin{table}[tb]
\begin{ruledtabular}
\begin{tabular}{ccccccc}
$\widetilde\Lambda$ & $\widetilde\chi_c$ & $\widetilde r_n$ & $\widetilde w$ & $\widetilde r_n/\widetilde w$ & $\widetilde\gamma$ & $\widetilde\chi_c^{\rm re}$ \\
\hline
$0.04$   & $83.35$ & $0.0072$ & $0.023$ & $0.32$ & $234$ & $75.91$ \\
$0.05$   & $66.14$ & $0.0088$ & $0.028$ & $0.31$ & $234$ & $60.58$ \\
$0.06$   & $54.77$ & $0.0103$ & $0.034$ & $0.30$ & $234$ & $50.47$ \\
$0.075$  & $43.52$ & $0.0126$ & $0.042$ & $0.30$ & $234$ & $40.47$ \\
$0.0875$ & $37.17$ & $0.0144$ & $0.049$ & $0.30$ & $235$ & $34.80$ \\
$0.11$   & $29.49$ & $0.0176$ & $0.061$ & $0.29$ & $234$ & $27.96$ \\
$0.15$   & $21.70$ & $0.0232$ & $0.082$ & $0.28$ & $234$ & $21.03$ \\
$0.20$   & $16.52$ & $0.0300$ & $0.109$ & $0.27$ & $233$ & $16.40$ \\
$0.30$   & $11.57$ & $0.0432$ & $0.164$ & $0.26$ & $230$ & $11.96$ \\
$0.40$   & $9.25$  & $0.0567$ & $0.221$ & $0.26$ & $226$ & $9.85$ \\
$0.50$   & $7.93$  & $0.0710$ & $0.280$ & $0.25$ & $221$ & $8.64$ \\
$0.55$   & $7.47$  & $0.0785$ & $0.311$ & $0.25$ & $219$ & $8.22$ \\
\end{tabular}
\end{ruledtabular}
\caption{\textbf{Open-neck fold of the full model along $\boldsymbol{L_{\rm fold}}$.} Fold $\widetilde\chi_c$, neck radius $\widetilde r_n$, interface width $\widetilde w$, line tension computed on the vesicle $\widetilde\gamma=\gamma R_0/k_{\mathrm B}T$, and the fold $\widetilde\chi_c^{\rm re}$ of the reduced model.}
\label{tab:SM-foldvesicle}
\end{table}

At the fold the neck radius stays at $0.25$--$0.32$ times the interface width while both decrease more than tenfold, so the fold never enters the regime $w\ll r_n$ assumed by the ideal-neck condition. The line tension computed on the vesicle at the fold is nearly constant, $\widetilde\gamma=219$--$235$, or $\gamma_{\rm fold}R_0/\kappa=10.9$--$11.7$, and changes by less than $1\%$ for $\widetilde\Lambda\le0.2$. It exceeds the ideal-neck value $6.708$ because the interface, wider than the neck, is compressed, which steepens its composition gradients. Along a single branch, at $\widetilde\Lambda=0.15$, the line tension is $\widetilde\gamma\approx111$ while the neck is wider than the interface ($\widetilde r_n/\widetilde w\approx1.3$--$1.6$) and rises to $234$ at the fold ($\widetilde r_n/\widetilde w=0.28$). A planar interface at the same $\widetilde\chi_c$, computed with the formula of Sec.~\ref{sec:SM-linetension}, has $\widetilde\gamma_{\rm pl}=122$--$141$, or $6.1$--$7.0\,\kappa/R_0$, close to the ideal-neck value, and is about twice as wide as the interface at the fold.

\subsection{Approach to the narrow-interface limit in the reduced model}
\label{sec:SM-smalllambda}

\begin{figure}[h]
    \centering
    \includegraphics[width=\linewidth]{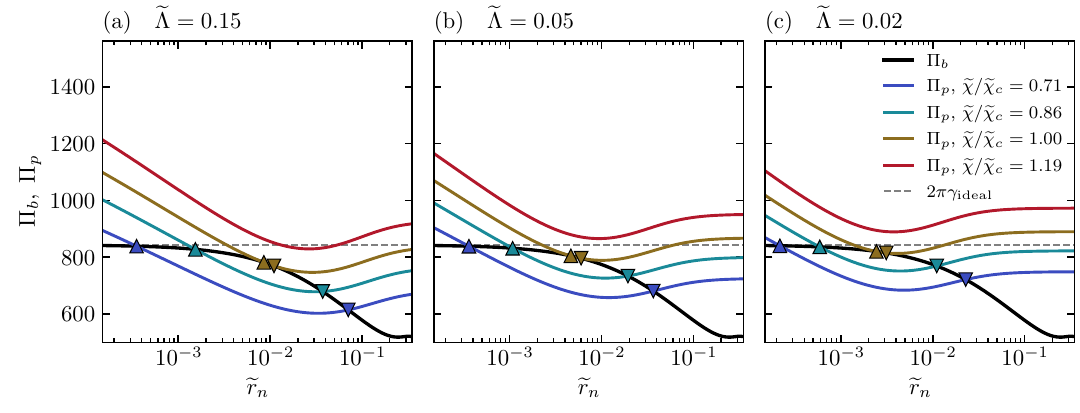}
    \caption{\textbf{Force balance at decreasing interface width.} Bending resistance $\Pi_b$ (black) and interfacial pull $\Pi_p$ (colors) of the reduced model, in units of $k_{\mathrm B}T/R_0$, against the neck radius at $\widetilde\Lambda=0.15$, $0.05$, and $0.02$ in (a)--(c). Panel (a) reproduces Fig.~2(c) of the main text, with $\widetilde\chi=15$, $18$, $21$, and $25$. In (b) and (c), $\widetilde\chi$ is chosen so that $\widetilde\chi/\widetilde\chi_c$, with $\widetilde\chi_c$ the fold of the reduced model at each $\widetilde\Lambda$, takes the same values $0.71$, $0.86$, $1.00$, and $1.19$ as in (a): $\widetilde\chi=43.2$, $51.9$, $60.5$, and $72.0$ in (b) and $109.8$, $131.7$, $153.7$, and $183.0$ in (c). Triangles mark $\Pi_p=\Pi_b$: $\blacktriangledown$, stable open-neck state; $\blacktriangle$, barrier top. The dashed line is $2\pi\gamma_{\rm ideal}$.}
    \label{fig:SM-smalllambda}
\end{figure}

The force balance of Fig.~2(c) of the main text, reproduced in Fig.~\ref{fig:SM-smalllambda}(a), is repeated at $\widetilde\Lambda=0.05$ and $0.02$ in Fig.~\ref{fig:SM-smalllambda}(b),(c), at the same distances from the fold. The resistance $\Pi_b$ is the same curve in all three panels (black curves in Fig.~\ref{fig:SM-smalllambda}(a)--(c)). The minimum of the pull keeps its depth, about $9\%$ below its value at $\widetilde r_n=0.3$, but moves to smaller neck radii, from $\widetilde r_n\approx0.03$ at $\widetilde\Lambda=0.15$ to $0.01$ and $0.005$ at $\widetilde\Lambda=0.05$ and $0.02$ [Fig.~\ref{fig:SM-smalllambda}(a)--(c)], following $\widetilde r_n\approx0.3(\widetilde\Lambda/\widetilde\chi)^{1/2}$. At the fold $\widetilde\chi_c$ of each $\widetilde\Lambda$, as in Fig.~2(d) of the main text, the prefactor of this scaling is $0.36$, $0.35$, $0.34$, $0.32$, and $0.29$ for $\widetilde\Lambda=0.05$, $0.10$, $0.15$, $0.30$, and $0.45$, and the optimal width at the minimum is $\widetilde\xi^*/\widetilde r_n=1.45$, $1.51$, $1.57$, $1.78$, and $1.98$. To the right of the minimum the pull is nearly flat over a growing range of neck radii [most clearly in Fig.~\ref{fig:SM-smalllambda}(c)], so the stable state ($\blacktriangledown$) is the intersection of a nearly horizontal line with $\Pi_b$, as for a prescribed line tension. The barrier top ($\blacktriangle$ in Fig.~\ref{fig:SM-smalllambda}(a)--(c)) retreats to very small radii, and at $\widetilde\chi/\widetilde\chi_c=0.71$ the barrier falls from $5.5$ to $2.6$ and $1.5\,k_{\mathrm B}T$ as $\widetilde\Lambda$ decreases from $0.15$ to $0.05$ and $0.02$. The fold, at which the two meet, lies on the narrow-neck side of the minimum of the pull, at $\widetilde r_n\approx0.010$, $0.005$, and $0.003$ for these three values of $\widetilde\Lambda$ [ochre curves, $\widetilde\chi/\widetilde\chi_c=1.00$, in Fig.~\ref{fig:SM-smalllambda}(a)--(c)], and is therefore confined to the last stage of closure, with a smaller barrier. As the interface narrows, the fold thus merges into the neck closure of the narrow-interface limit.

\section{Larger vesicle of the same membrane}
\label{sec:SM-larger}

\begin{figure}[h]
    \centering
    \includegraphics[width=0.75\linewidth]{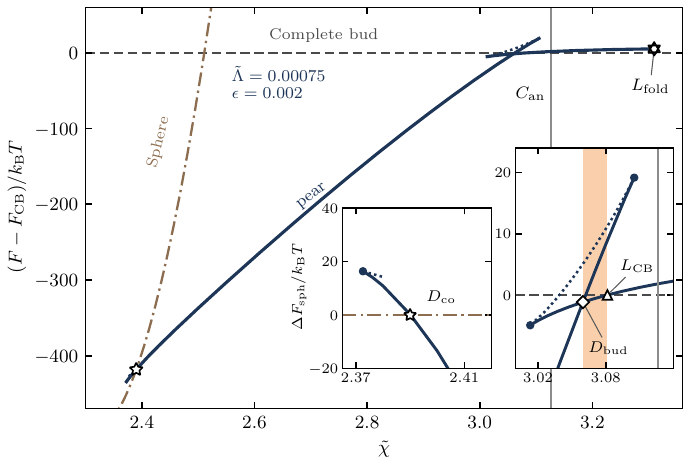}
    \caption{\textbf{Equilibrium branches of a larger vesicle.} Energy $F-F_{\rm CB}$ versus $\widetilde\chi$ at $R_0=1\,\mu$m ($\epsilon=0.002$, $\widetilde\Lambda=0.00075$, $\phi_0=0.2$), the membrane of Fig.~1(a) of the main text, with the same conventions: deformed branch (blue), uniform sphere (brown dash-dotted), complete budding (dashed). Solid (dotted) curves: stable (unstable) solutions; filled dots, folds. Symbols: $D_{\rm co}$ (\ding{73}), $D_{\rm bud}$ ({\large$\diamond$}), $L_{\rm CB}$ ($\triangle$), $L_{\rm fold}$ (\ding{65}). Vertical gray line: $C_{\rm an}$, where the sphere lies $5.8\times10^3\,k_{\rm B}T$ above complete budding, off the scale. Insets: enlargements of the energy curve near the onset of phase separation, measured from the sphere (left), and near the Gibbs loop, with the interval in which the open-neck shape is lowest in energy shaded (right).}
    \label{fig:SM-larger}
\end{figure}

At fixed $\kappa$, $a_p$ and $\Lambda$, raising $R_0$ from $100\,$nm to $1\,\mu$m lowers both $\epsilon$ and $\widetilde\Lambda$ by a factor of $100$ and leaves $\widetilde\chi$ and $\phi_0$ unchanged. The membrane of $\widetilde\Lambda=0.075$ in the main text then has $\epsilon=0.002$ and $\widetilde\Lambda=0.00075$. These are new solutions, not a rescaling of those at $\epsilon=0.2$ (Sec.~\ref{sec:SM-shape}). Recomputing the pear and open-neck parts for $\widetilde\chi=3.045$--$3.095$ with a relative tolerance of $10^{-4}$ instead of $10^{-3}$ changes the energies by at most $0.02\,k_{\rm B}T$.

The branch is shown in Fig.~\ref{fig:SM-larger} and compared with $R_0=100\,$nm in Table~\ref{tab:SM-larger}; its structure is the same as at $R_0=100\,$nm. The lowest-energy state passes from the sphere to the pear shape at $D_{\rm co}$ (left inset of Fig.~\ref{fig:SM-larger}), to the open-neck shape at $D_{\rm bud}$, and to complete budding at $L_{\rm CB}$ (right inset of Fig.~\ref{fig:SM-larger}). The branch folds back twice to form a Gibbs loop (right inset), and the stable open-neck part ends at $L_{\rm fold}$ (main panel). The neck radius is close to the interface width at $D_{\rm bud}$ and about $0.3$ of it at $L_{\rm fold}$ at both sizes.

All transitions move toward the binodal, which passes through $\phi_0=0.2$ at $\widetilde\chi=2.31$, so the Gibbs loop narrows from a width of $4.1$ in $\widetilde\chi$ to $0.09$ and the open-neck interval from $0.31$ to $0.022$. The domains are no longer pure ($\phi_{\min}\approx0.07$ at $D_{\rm bud}$), and the interface is wider in physical units ($63\,$nm against $10\,$nm), because the threshold is reached at a lower $\widetilde\chi$. At $L_{\rm fold}$ the neck radius and the interface width are $8.6$ and $30\,$nm, against $1.3$ and $4.2\,$nm at $R_0=100\,$nm. Only the position of $C_{\rm an}$ relative to the other transitions changes: at $R_0=100\,$nm it lies just above $D_{\rm co}$ and far below budding, whereas at $R_0=1\,\mu$m, $\widetilde\chi_{\rm an}=3.127$ lies above $D_{\rm bud}$ ($3.060$), $L_{\rm CB}$ ($3.082$), and the upper fold of the Gibbs loop, which ends the pear part ($3.105$). The sphere is therefore linearly stable throughout the pear and open-neck interval, and a sphere that remains on its branch up to $C_{\rm an}$ finds no stable pear shape there. The unstable part linking the lower fold of the deformed branch ($\widetilde\chi=2.373$) to the sphere at $C_{\rm an}$ was not followed, so the stability of the branch at $1\,\mu$m is assigned by analogy with $R_0=100\,$nm and by exchange of stability at its folds.

\begin{table}[h]
\begin{ruledtabular}
\begin{tabular}{lcc}
 & $R_0=100\,$nm & $R_0=1\,\mu$m \\
\hline
$\epsilon$; $\widetilde\Lambda$ & $0.2$; $0.075$ & $0.002$; $0.00075$ \\
$D_{\rm co}$ & $2.95$ & $2.390$ \\
$C_{\rm an}$ & $3.28$ & $3.127$ \\
Folds of the Gibbs loop & $26.5$, $30.6$ & $3.013$, $3.105$ \\
$D_{\rm bud}$ & $28.5$ & $3.060$ \\
$L_{\rm CB}$ & $28.8$ & $3.082$ \\
$L_{\rm fold}$ & $43.5$ & $3.310$ \\
$w$ at $D_{\rm bud}$ (open neck) & $10\,$nm & $63\,$nm \\
$\widetilde r_n/\widetilde w$ at $D_{\rm bud}$ & $1.0$ & $1.13$ \\
$\gamma R_0/\kappa$ at $D_{\rm bud}$ & $5.8$ & $6.3$ \\
$(F-F_{\rm CB})/k_{\rm B}T$ at $D_{\rm bud}$ & $-0.4$ & $-1.2$ \\
$\widetilde r_n/\widetilde w$ at $L_{\rm fold}$ & $0.30$ & $0.29$ \\
$r_n$; $w$ at $L_{\rm fold}$ & $1.3$; $4.2\,$nm & $8.6$; $30\,$nm \\
$\gamma R_0/\kappa$ at $L_{\rm fold}$ & $11.7$ & $12.5$ \\
\end{tabular}
\end{ruledtabular}
\caption{\textbf{The membrane of $\boldsymbol{\widetilde\Lambda=0.075}$ at two vesicle sizes.} Here $\gamma$ is the line tension computed on the vesicle.}
\label{tab:SM-larger}
\end{table}

\section{Thermal lifetime of the open-neck state}
\label{sec:SM-lifetime}

Whether a barrier of a few $k_{\mathrm B}T$ makes the open-neck state observable depends on how it compares with $k_{\mathrm B}T$, the thermal energy per degree of freedom. The barrier $\Delta\widetilde F$ is measured along a single collective coordinate, the neck radius, with all other degrees of freedom relaxed. Crossing it requires an energy $\Delta F$ in that one coordinate; the $k_{\mathrm B}T$ carried by each of the many other modes is spread over directions that do not advance the neck. In the full model the barrier is the energy difference between the stable open-neck branch and the neighboring unstable branch at the same $\widetilde\chi$. The escape rate therefore has the Kramers form
\begin{equation}
k_{\rm esc}\simeq\nu\,\exp\!\left(-\frac{\Delta F}{k_{\mathrm B}T}\right),
\end{equation}
in which the other modes enter only through the prefactor, by the ratio of their fluctuation spectra at the minimum and at the barrier top.

The attempt frequency $\nu$ is set by the viscous relaxation of the membrane shape over the size $L$ of the region that moves. Two dissipation channels act in series. The surrounding water, of viscosity $\eta\approx10^{-3}\,$Pa\,s, gives $\nu\sim\kappa/(\eta L^3)$. The membrane itself, of surface viscosity $\eta_s$, gives $\nu\sim\kappa/(\eta_sL^2)$, because closing the neck requires lipid to flow within the membrane plane. Together,
\begin{equation}
\nu\sim\frac{\kappa}{\eta L^3+\eta_s L^2}.
\end{equation}
The membrane term dominates when $L$ is below the Saffman--Delbr\"uck length $\ell_{\rm SD}=\eta_s/\eta$~\cite{SaffmanDelbruck1975}. For lipid bilayers $\eta_s\approx4\times10^{-9}$--$6\times10^{-8}\,$Pa\,s\,m~\cite{Faizi2022}, so $\ell_{\rm SD}\approx4$--$60\,\mu$m, far above both the neck radius, $L\approx7\,$nm, and the vesicle radius, $L=R_0=100\,$nm. For $\kappa=20k_{\mathrm B}T$ this gives $\nu\approx3\times10^{4}$--$4\times10^{5}\,$s$^{-1}$ if only the neck moves and $\nu\approx10^{2}$--$2\times10^{3}\,$s$^{-1}$ if the whole vesicle does. Taking $\nu=10^{2}$--$10^{6}\,$s$^{-1}$ to cover this range gives the lifetimes $1/k_{\rm esc}$ of Table~\ref{tab:SM-lifetime}.

\begin{table}[h]
\begin{ruledtabular}
\begin{tabular}{ccc}
$\Delta F/k_{\mathrm B}T$ & $\exp(-\Delta F/k_{\mathrm B}T)$ & Lifetime \\
\hline
$5.5$ & $4\times10^{-3}$  & $2\times10^{-4}$--$2\,$s \\
$10$  & $5\times10^{-5}$  & $2\times10^{-2}$--$2\times10^{2}\,$s \\
$20$  & $2\times10^{-9}$  & $5\times10^{2}$--$5\times10^{6}\,$s \\
$40$  & $4\times10^{-18}$ & $>10^{11}\,$s \\
\end{tabular}
\end{ruledtabular}
\caption{\textbf{Thermal lifetime.} Order-of-magnitude lifetime of a state protected by a barrier $\Delta F$, for attempt frequencies $\nu=10^{2}$--$10^{6}\,$s$^{-1}$.}
\label{tab:SM-lifetime}
\end{table}

A lifetime of $100\,$s requires $\Delta F\approx9$--$18\,k_{\mathrm B}T$. The barriers found here, from about $1$ to $9\,k_{\mathrm B}T$ [Fig.~2(b) of the main text], correspond to lifetimes between microseconds and about a minute. The same conclusion follows from the fluctuations of the neck itself: at $\widetilde\Lambda=0.15$ and $\widetilde\chi=15$ the reduced landscape has curvature $\partial^2\widetilde F_{\rm min}/\partial\widetilde r_n^2\approx1.9\times10^{3}$ at its minimum, so the neck radius fluctuates thermally by $2.3\,$nm about a mean of $7.1\,$nm; at $\widetilde\chi=18$ the corresponding numbers are $1.9\,$nm and $3.7\,$nm. For the parameters used here the open-neck state is therefore short-lived for most barrier heights, and only the largest barriers, near $9\,k_{\mathrm B}T$, give lifetimes approaching a minute. Below the fold, the barrier thus delays neck closure but does not arrest budding for long.

These estimates are for $\kappa=20k_{\mathrm B}T$, at which the barriers reach $0.27\kappa$ in the reduced model and about $0.5\kappa$ in the full branches over the range of Fig.~2(b). The estimate is one of orders of magnitude only. The Kramers form assumes $\Delta F\gg k_{\mathrm B}T$ and is only indicative for the smallest barriers, near the fold. It also neglects the fluctuation prefactor, the detailed hydrodynamics of the neck, and the friction between the two monolayers, which change $\nu$ but not the exponent.

\clearpage
\bibliography{reference}